\documentclass[superscriptaddress]{revtex4-2}
\usepackage{amssymb,amsmath,epsfig}
\usepackage[colorlinks=true, pdfstartview=FitV, linkcolor=blue, citecolor=red, urlcolor=magenta, breaklinks=true]{hyperref}
\usepackage{subfigure}
\usepackage{amsfonts}
\usepackage{multirow}
\usepackage{graphicx,epsfig} 
\usepackage{subfigure}
\usepackage{comment}
\graphicspath{{Fig/}}
\usepackage{orcidlink}

\begin{document}
\title{New noncommutative dS-Schwarzschild black hole: Thermodynamics, quasinormal modes and shadow}
\author{M. A. Anacleto  \orcidlink{0000-0003-4625-7322}}\email{anacleto@df.ufcg.edu.br}
\affiliation{Departamento de F\'{\i}sica, Universidade Federal de Campina Grande
Caixa Postal 10071, 58429-900 Campina Grande, Para\'{\i}ba, Brazil}
\affiliation{Unidade Acad\^emica de Matem\'atica, Universidade Federal de Campina Grande
\\
58429-900 Campina Grande, Para\'{\i}ba, Brazil}

\author{J. A. V. Campos  \orcidlink{0000-0002-4252-2451}}
\email{joseandrecampos@gmail.com}
\affiliation{Departamento de F\'{\i}sica, Universidade Federal de Campina Grande
Caixa Postal 10071, 58429-900 Campina Grande, Para\'{\i}ba, Brazil}

\author{F. A. Brito  \orcidlink{0000-0001-9465-6868}}
\email{fabrito@df.ufcg.edu.br}
\affiliation{Departamento de F\'{\i}sica, Universidade Federal de Campina Grande
Caixa Postal 10071, 58429-900 Campina Grande, Para\'{\i}ba, Brazil}
\affiliation{Unidade Acad\^emica de Matem\'atica, Universidade Federal de Campina Grande
\\
58429-900 Campina Grande, Para\'{\i}ba, Brazil}

\author{E. Passos  \orcidlink{0000-0003-1718-6385}}
\email{passos@df.ufcg.edu.br}
\affiliation{Departamento de F\'{\i}sica, Universidade Federal de Campina Grande
Caixa Postal 10071, 58429-900 Campina Grande, Para\'{\i}ba, Brazil}
\affiliation{Unidade Acad\^emica de Matem\'atica, Universidade Federal de Campina Grande
\\
58429-900 Campina Grande, Para\'{\i}ba, Brazil}

\begin{abstract}
In this paper, we construct a new effective metric implemented by noncommutativity, through a new approach to Lorentzian mass distribution. 
In this way, we have obtained a noncommutative dS-Schwarzschild black hole-type metric function with a global monopole term. We analyze the horizon structure and thermodynamic properties, obtaining modifications to the Hawking temperature as well as the heat capacity, which suggests the possible formation of a black hole remnant.
Quasinormal modes are calculated using the sixth-order WKB approximation, the results reveal an interplay between the noncommutativity parameter and the cosmological coupling, leading to a reversal in how the oscillation frequencies depend on noncommutativity. Furthermore, we investigate the eikonal correspondence between quasinormal modes and unstable circular null geodesics, analyzing the angular frequency and the Lyapunov exponent. Finally, we examine the black hole shadow as seen by a static observer at a finite radial position. We find that the critical impact parameter exhibits an inversion in its dependence on noncommutativity, while the maximum apparent radius of the shadow decreases as the model parameters increase.
\end{abstract}
\maketitle
\pretolerance10000
\section{Introduction}

In general relativity, there are objects known as black holes that arise as solutions to Einstein's equations.
Therefore, black holes are specified by mass, electric charge, and angular momentum, and they play an important role in modern physics. 
Furthermore, they serve as a large laboratory for exploring gravitational radiation and its oscillations, as well as understanding their relationships involving gravity, quantum mechanics, and thermodynamics~\cite{Bekenstein:1973ur, Hawking:1975vcx}. 
In recent years, there have been great advances through important experimental results in the study of black holes.
Key highlights include: the first detection of gravitational waves by the LIGO-Virgo collaboration~\cite{LIGOScientific:2016lio,LIGOScientific:2017vwq}; the KAGRA laboratory (Kamioka Gravitational Wave Detector), which enables the detection of signals such as GW250114~\cite{LIGOScientific:2025rid}; and the study of black hole properties after collisions and analyses of their spectroscopy~\cite{LIGOScientific:2025wao}; and the imaging of supermassive black hole shadows by the Event Horizon Telescope (EHT)~\cite{EventHorizonTelescope:2019dse,EventHorizonTelescope:2019ths,EventHorizonTelescope:2022wkp}.
The work of Bekenstein and Hawking established that black holes emit thermal radiation (known as Hawking radiation) and also possess entropy proportional to the area of the event horizon. 
Moreover, many studies of thermodynamic properties have been explored in the physics of black holes~\cite{Bardeen:1973gs}. 
Besides, in the description of astrophysical black holes, it is expected that quantum gravity effects may arise in the vicinity of spacetime singularities and at very short distance scales.
Hence, various theoretical frameworks have been developed to incorporate quantum corrections into the study of black holes in order to eliminate singularities.

It is well known that singularities are predicted by general relativity in black hole solutions and that such singularities are located in the inner region of the black hole.
In the literature, several proposals have been introduced in black hole physics aimed at avoiding such singularities.
In particular, by considering noncommutativity, regular black hole solutions have been constructed to remove the singularities found in the Schwarzschild metric.
In~\cite{Nicolini:2005vd}, noncommutativity was incorporated into the Schwarzschild black hole metric function by replacing the matter source with a Gaussian distribution. 
In addition, another way to modify the source of matter has been to use a Lorentzian distribution~\cite{Nozari:2008rc}.
Furthermore, by applying a Lorentzian distribution in the construction of effective metrics for noncommutative black holes, studies have been carried out to investigate black hole thermodynamic properties~\cite{Liang:2012vx,Anacleto:2020efy,Anacleto:2020zfh,Wang:2024jlj,Tan:2024jkj}, scattering processes~\cite{Anacleto:2019tdj,Anacleto:2022shk,Jha:2022nzd}, quasinormal modes~\cite{Campos:2021sff,Jha:2022bpv,Saleem:2023pyx,Toghrai:2026kpl,Hamil:2025fbn,Ahmed:2025iqz,Hamil:2025vey,Hamil:2024ppj}, and shadow~\cite{Zeng:2021dlj,Maceda:2020rpv,Zeng:2022fdm,AraujoFilho:2024rss,Anacleto:2026hkb,Sereewat:2026vee,Lekbich:2023cjz} as well as other applications~\cite{AraujoFilho:2025rzh,AraujoFilho:2025rwr,Javed:2026zxq,Silva:2026jml,Silva:2023bsu,Wang:2024fiz}.
In the study of the thermodynamic properties of noncommutative black holes introduced by a Lorentzian distribution, the Hawking temperature is regularized by eliminating the singularity in the mass limit going to zero, and from the analysis of the specific heat capacity, a stability condition of the black hole is obtained, making it a black hole remnant. 
The study of the interaction between matter fields and black holes via scattering processes is of great relevance in theoretical and experimental physics, enabling an understanding of aspects such as formation, stability, and gravitational wave emission.
Disturbances subject to special conditions that occur near the event horizon are called quasinormal modes.
The frequencies of quasinormal modes are complex, with the real part responsible for the oscillation frequency and the imaginary part providing the damping ratio of the modes.
In addition to the study of quasinormal modes, there is the analysis of the shadow radius of black holes. 
Investigating the shadow is an important way to gather information about the geometry surrounding a black hole, leading to a better understanding of the properties in the vicinity of the event horizon.

In our study, motivated by all these previous works, we construct a new metric for a noncommutative dS-Schwarzschild black hole, generated by a new Lorentzian distribution density.
For this purpose, we consider as a starting point an effective metric function that treats the contribution of noncommutativity as a quantum correction induced from a new Lorentzian density distribution, and not as a regularized metric function.
The resulting metric function exhibits a term associated with an effective cosmological constant and a term of the global monopole type.
Thus, in the present work, we will focus on the analysis of thermodynamic properties, quasinormal modes, and shadow radius. 
We initially examined the thermodynamic properties by computing the Hawking temperature, entropy, and specific heat capacity. 
As a result, we show that the Hawking temperature no longer diverges in the limit where the horizon radius of a Schwarzschild black hole approaches zero, being regularized by the effect of the noncommutativity parameter. Furthermore, logarithmic corrections to the entropy are obtained, and the condition for the formation of a black hole remnant is derived from the specific heat capacity. 

Following this, we determine the quasinormal modes using the sixth-order WKB approximation method.
Quasinormal modes are characterized by discrete complex frequencies determined by the geometry of spacetime and by appropriate boundary conditions. In an asymptotically de Sitter spacetime, these conditions correspond to purely ingoing waves at the event horizon and purely outgoing waves at the cosmological horizon. The real part of the quasinormal frequency corresponds to the oscillation frequency, while the imaginary part describes the damping ratio.
Our results show that the dependence of oscillation frequencies on the noncommutative parameter $\Theta$ varies with the cosmological coupling parameter $\lambda$, while damping rates show a reduction with increasing $\lambda$.
In addition, we analyze the critical impact parameter and the apparent shadow radius for static observers. We verify that the apparent shadow radius is influenced by both the noncommutative parameter and the cosmological coupling, reflecting the additional dependence on the observer's position.
The correspondence between quasinormal modes and unstable photon orbits is also examined in the eikonal regime, providing a geometrical connection between the dynamical and optical properties of the black hale.

The paper is organized as follows. In Sec.~\ref{secII}, we consider the influence of noncommutativity on the Schwarzschild black hole metric to determine the Hawking temperature, entropy, and specific heat capacity.
In Sec.~\ref{secIII}, we investigated the effect of noncommutativity on the calculation of quasinormal frequencies by applying the WKB approximation method.
In Sec.~\ref{secIV}, we determined the shadow radius of the noncommutative dS-Schwarzschild black hole.
In Sec.~\ref{conc}, we make our final considerations.

\section{Noncommutative dS-Schwarzschild Black hole }
\label{secII}
In this work, we propose a modification of the conventional Lorentzian mass density, introducing an additional radial dependence governed by a coupling parameter $\lambda$. Thus, instead of introducing a cosmological contribution independently into the metric function, this contribution can arise directly from the noncommutative matter distribution.
For this, we consider \textit{a new mass density}, given by:
\begin{eqnarray}
 \rho_{\theta}(r)=\frac{\sqrt{\theta}M\left(1+\lambda r^2  \right)^2}{\pi^{3/2}(r^2 + \pi \theta)^2},   
\end{eqnarray}
where $\theta$ is the noncommutative parameter with the dimension of $length^{2}$, $M$ denotes the mass parameter of the underlying Lorentzian profile, and $\lambda$ is a coupling parameter with the dimension of $length^{-2}$. 

The smeared mass distribution function is given by
\begin{eqnarray}
\mathcal{M}_{\theta}&=&\int_0^r 4\pi r^2\rho_{\theta}(r)dr, 
\\
&=&\frac{2 M \sqrt{\theta}}{3\sqrt{\pi}} \left[2 r^3 \lambda^2 - 12 r \lambda (-1 + \pi \theta \lambda) - \frac{3 r (-1 + \pi \theta \lambda)^2}{r^2 + \pi \theta} 
+ \frac{3 (-1 + \pi \theta \lambda) (-1 + 5 \pi \theta \lambda)}{\sqrt{\pi\theta}} \tan^{-1}\left[\frac{r}{\sqrt{\pi\theta}}\right]\right].
\end{eqnarray}
At this point, we note that the metric function, $f(r)=1-2\mathcal{M}_{\theta}/r$, obtained from the mass distribution above, is regular at $r=0$. 
Here, instead of applying the regularized metric, our proposal consists of treating the effect of noncommutativity as a quantum correction that incorporates the contribution of the parameter $\theta$ into the effective metric. This is done by expanding the mass distribution up to first order in $\sqrt{\theta}$. Thus, we have
\begin{eqnarray}
 \mathcal{M}_{\theta}=  M + \frac{8 M \sqrt{\theta}\lambda r}{\sqrt{\pi}} - \frac{4M\sqrt{\theta}}{\sqrt{\pi}r} + \frac{4M\sqrt{\theta}\lambda^2 r^3}{3\sqrt{\pi}} 
+ \mathcal{O}(\theta,\theta^{3/2}). 
\end{eqnarray}
Therefore, we find the following line element for the noncommutative dS-Schwarzschild black hole:
\begin{eqnarray}
ds^2= f(r)dt^2 - \frac{dr^2}{f(r)} - r^2d\Omega^2,   
\label{metric1}
\end{eqnarray}
where the metric function is
\begin{eqnarray}
f(r)&=&1- \frac{2\mathcal{M}_{\theta}}{r}= 1 - \frac{16 M \sqrt{\theta}\lambda}{\sqrt{\pi}} - \frac{2M}{r} + \frac{8M\sqrt{\theta}}{\sqrt{\pi}r^2} 
- \frac{8M\sqrt{\theta}\lambda^2 r^2}{3\sqrt{\pi}},
\\
&=&1 - {16 M {\Theta}\lambda} - \frac{2M}{r} + \frac{8M{\Theta}}{r^2} 
- \frac{8M{\Theta}\lambda^2 r^2}{3},
\label{fuc_metric1}
\end{eqnarray}
where we have defined $\Theta\equiv \sqrt{\theta}/\sqrt{\pi}$ and now the parameter $\Theta$ has a \textit{length} dimension.

Note that in the metric function, an effective cosmological constant, $\Lambda_{\theta}={8M{\Theta}\lambda^2}$, is generated due to the noncommutativity effect, as well as a global monopole term, $8\pi\eta^2_{\theta}$ with $\eta^2_{\theta}={2 M {\Theta}\lambda}/{\pi}$, and an effective charge term, $Q^2_{\theta}={8M{\Theta}}$.

Next, we determine the radii of the horizons, imposing that $f(r)=0$. 
Therefore, we have the following equation to find the roots:
\begin{eqnarray}
\left(1- 16 M {\Theta}\lambda  \right)r^2  - 2 M r  +  {8 M{\Theta}}
- \frac{8 M {\Theta}\lambda^2 r^4}{3}=0,
\end{eqnarray}
Now we can rewrite the equation as follows~\cite{Visser:2012wu}:
\begin{eqnarray}
\left(r- r_+ \right) \left(r- r_- \right) - \frac{8M \Theta\lambda^2 r^4}{3 \left(1- 16 M\Theta\lambda \right)}=0,
\end{eqnarray}
where
\begin{eqnarray}
r_+=\frac{M + \sqrt{M^2 - 8 M\Theta \left(1-16\lambda M\Theta\right) }}{\left(1- 16 M{\Theta}\lambda  \right)}, \quad  \text{and} \quad r_-=\frac{M - \sqrt{M^2 - 8M\Theta\left(1-16\lambda M\Theta\right)}}{\left(1- 16 M {\Theta}\lambda  \right)}.
\end{eqnarray}

Therefore, solving perturbatively to the first approximation, we have
\begin{eqnarray}
 r = r_{\pm} + \frac{8 M\Theta\lambda^2 r^4}{3\left(r- r_{\mp} \right)\left(1- 16 M {\Theta}\lambda  \right)}. 
\end{eqnarray}
For the event horizon, we obtain
\begin{eqnarray}
r_h &=& \dfrac{M}{1-16M\Theta\lambda} + \dfrac{\sqrt{M\left(M-8\Theta+128M\Theta^{2}\lambda\right)}}{1-16M\Theta\lambda}+\dfrac{4M\Theta\lambda^{2}\left[M+ \sqrt{M\left(M-8\Theta+128M\Theta^{2}\lambda\right)}\right]^{4}}{3\left(1-16M\Theta\lambda\right)^{4}\sqrt{M\left(M-8\Theta+128M\Theta^{2}\lambda\right)}}\label{eqrh1}\\
&=& 2 M  - {4\Theta} + 32 \lambda\Theta M^2 +  \frac{64\Theta\lambda^2 M^4}{3} + \mathcal{O}(\Theta^2), 
\label{eqrh}
\end{eqnarray}
or 
\begin{eqnarray}
r_h= r_s  - {4\Theta} + 8 \lambda\Theta r_s^2 +  \frac{4\Theta\lambda^2 r_s^4}{3} + \mathcal{O}(\Theta^2),    
\end{eqnarray}
where $r_s=2M$ is the radius of the event horizon of the Schwarzschild black hole.

\begin{figure}[h!]
   \centering
   \includegraphics[width=.45\textwidth]{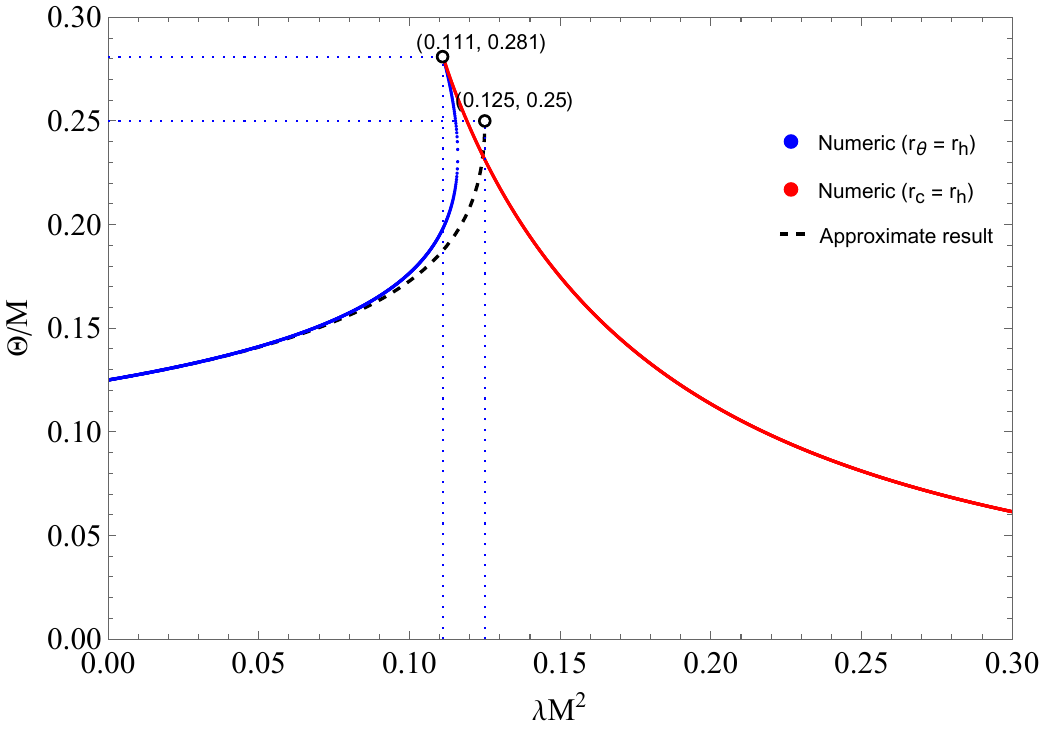}
   \caption{The figure, we show the region of admissible parameters in the $(\lambda M^{2},\Theta/M)$ plane. The blue ($r_{\theta}=r_{h}$) and red ($r_{c}=r_{h}$) curves represent the numerical solutions of the extremality conditions, while the dashed black curve shows the approximate analytical result given by~\eqref{Theta_lambda}.}
   \label{Theta_vs_Lamb}
\end{figure}

\begin{figure}[h!]
   \centering
 \subfigure[]{\includegraphics[width=.45\textwidth]{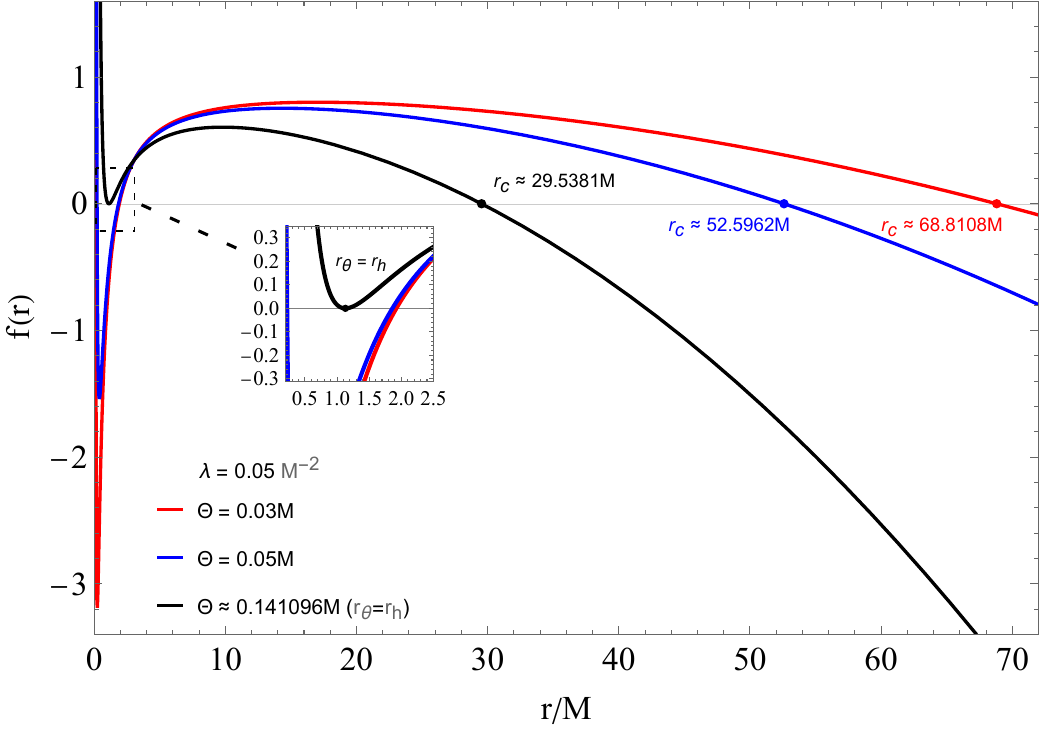}\label{fr_Lambda005}}
 \quad
 \subfigure[]{\includegraphics[width=.45\textwidth]{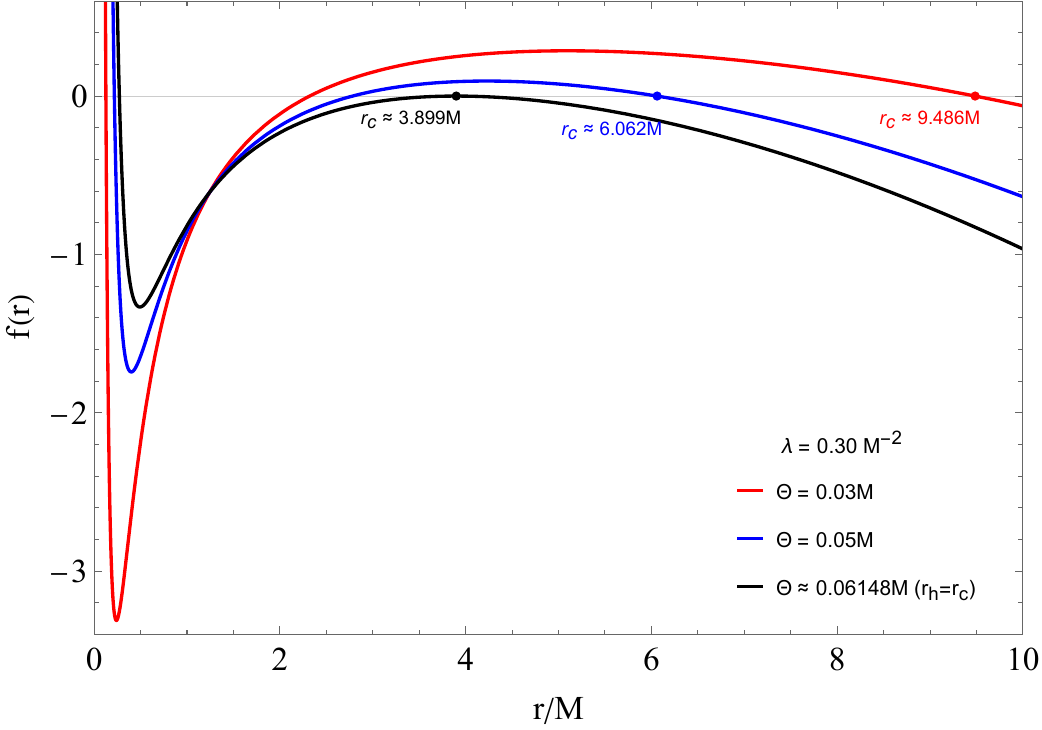}\label{fr_Lambda03}}
   \caption{ In (a) the behavior of the metric function for the noncommutative dS-Schwarzschild black hole with $\lambda M^2 = 0.05$, the event horizon coincides with the inner horizon at $\Theta/M\approx 0.141096$. In (b) and $\lambda M^2 = 0.3$, we have $r_{h}=r_{c}$ at $\Theta/M\approx  0.06148$.}
   \label{figf}
\end{figure}

And for the internal horizon we find
\begin{eqnarray}
r_{\theta}&=&  \dfrac{M}{1-16M\Theta\lambda} - \dfrac{\sqrt{M\left(M-8\Theta+128M\Theta^{2}\lambda\right)}}{1-16M\Theta\lambda}-\dfrac{4M\Theta\lambda^{2}\left[M - \sqrt{M\left(M-8\Theta+128M\Theta^{2}\lambda\right)}\right]^{4}}{3\left(1-16M\Theta\lambda\right)^{4}\sqrt{M\left(M-8\Theta+128M\Theta^{2}\lambda\right)}} \label{eqrtheta1}\\
&=& {4\Theta} + \mathcal{O}(\Theta^2),
\label{eqrtheta}
\end{eqnarray}
The metric function \eqref{fuc_metric1} can be factorized in terms of  $r_{\theta}$ as $r_{h}$ as
\begin{eqnarray}
f(r)=\frac{\left(r-r_h\right) \left(r-r_{\theta }\right) \left(3-\lambda ^2 r r_h r_{\theta } \left(r_h+r_{\theta }+r\right)\right)}{r^2 \left(\lambda ^2 r_h^3 r_{\theta }+\lambda ^2 r_h^2 r_{\theta }^2+\lambda  r_h r_{\theta } \left(\lambda  r_{\theta }^2+6\right)+3\right)}.
\label{fuc_metric}
\end{eqnarray}
From this expression, we define a cosmological horizon
\begin{eqnarray}
    r_{c} = \dfrac{\sqrt{12r_{h}r_{\theta}+r_{h}^{2}r_{\theta}^{2}\lambda^{2}\left(r_{h}+r_{\theta}\right)^{2}}}{2r_{h}r_{\theta}\lambda}-\dfrac{r_{h}+r_{\theta}}{2},
\end{eqnarray}
valid for $\lambda \neq 0$, with the ordering $r_{\theta}<r_{h}<r_{c}$. 
We can approximate the limits for the parameters $\Theta$ and $\lambda$ along the branch $r_{\theta}=r_{h}$, by examining the discriminant appearing in the expression for the inner and event horizons, presented in \eqref{eqrtheta1} and \eqref{eqrh1}, respectively. Requiring the discriminant to be non-negative $M-8\Theta+128M\Theta^{2}\lambda > 0$, and imposing the equality at the critical configuration, we obtain
\begin{eqnarray}
\Theta/M =\dfrac{1-\sqrt{1-8M^2\lambda}}{32M^{2}\lambda}.
\label{Theta_lambda}
\end{eqnarray}
This approximate expression requires $\lambda <1/8M^{2}$. In the limit $\lambda \rightarrow 0$ we recover the constraint for the case involving only non-commutativity, namely $\Theta = M/8$.
Figure~\ref{Theta_vs_Lamb} illustrates the behavior of $\Theta/M$ versus $\lambda M^{2}$. The dashed black curve delineates the range of values obtained via the approximate expression \eqref{Theta_lambda}, in this case, the maximum point corresponds to the parameter values $\lambda M^{2}=0.125$ and $\Theta/M=0.25$. 
For comparison, we also present the numerical solution of the extremal conditions $f(r)=f'(r)=0$, identifying the branches associated with $r_{\theta}=r_{h}$ (blue points) and $r_{c}=r_{h}$(red points), these branches are located in the triply degenerate configuration $\lambda M^{2}\simeq 0.111$ and $\Theta/M \simeq 0.281$, as shown in the figure.
This triple degeneracy can be confirmed analytically by solving the relation $f(r)=f'(r)=f''(r)=0$, from which we obtain the following values for the parameter $\lambda M^{2}=1/9$, $\Theta/M=9/32$ and $r/M=3$, that is, $r_{\theta}=r_{h}=r_{c}=3M$.
Thus, physically feasible configurations are identified by requiring three distinct positive roots of the horizon equation, with the order.
Fig~\ref{figf} shows the behavior of the metric function \eqref{fuc_metric}, obtained by fixing the parameter $\lambda=0.05M^{-2}$ in Fig~\ref{fr_Lambda005} for a noncommutative parameter $\Theta \approx 0.141096M$, the event horizon and the inner horizon coincide, whereas for $\lambda=0.3M^{-2}$ in Fig~\ref{fr_Lambda03} for $\Theta \approx 0.06148M$, the event horizon and the cosmological horizon coincide. The position of the cosmological horizon ($r_c$) is highlighted for each case, an increase in non-commutativity results in a smaller $r_c$.


\subsection{Thermodynamics for a  noncommutative dS-Schwarzschild black hole}
The thermodynamic properties of black holes are closely related to their horizon structure and provide important information about the effects of modifications to the underlying spacetime geometry.
In such a way that in noncommutative dS-Schwarzschild geometry, the interaction between the noncommutative parameter $\Theta$ and the cosmological coupling $\lambda$ can modify the thermodynamic properties of the black hole.

First, using the horizon condition $f(r_{h})=0$, the mass parameter can be expressed in terms of the event horizon radius as 
 \begin{eqnarray}
  M = \dfrac{3r_{h}^{2}}{2\left(3r_{h}-12\Theta + 24 r_{h}^{2}\Theta\lambda +4r_{h}^{4}\Theta \lambda^{2} \right)}.
 \label{eqM}
\end{eqnarray}
In this case, for a noncommutative dS-Schwarzschild black hole, using the metric function~\eqref{fuc_metric1}, the Hawking temperature reads:
\begin{eqnarray}
  T_{H} &=& \dfrac{1}{4\pi}\left.\dfrac{df(r)}{dr}\right|_{r=r_{h}}  = \dfrac{3r_{h}-24\Theta-8r_{h}^{4}\Theta\lambda^{2}}{4r_{h}\pi\left(3r_{h}-12\Theta+24r_{h}^{2}\Theta\lambda+4r_{h}^{4}\Theta\lambda^{2}\right)},
 \label{eqTh}
 \\
 &=&\frac{(r_s - 12 \Theta +8 \Theta \lambda r_s^2 - 4 \Theta \lambda^2 r_s^4/3)}
 {4 \pi (r_s - 8 \Theta + 16 \Theta \lambda r_s^2 + 
 8 x^4 \Theta \lambda^2 r_s^4/3) (r_s - 4 \Theta +8 \Theta \lambda r_s^2 + 4 \Theta \lambda^2 r_s^4/3)} .
\end{eqnarray}

\begin{figure}[htbp]
   \centering
    \includegraphics[scale=0.5]{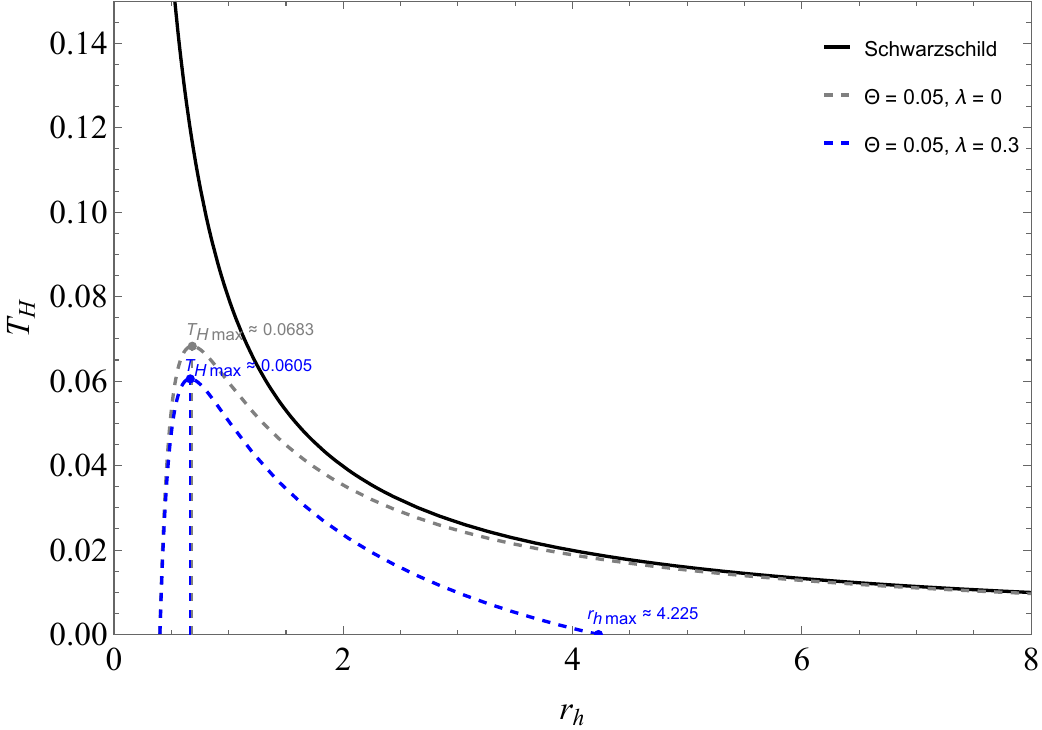}
    \caption{Hawking temperature for  Schwarzschild case ($\Theta=0$), noncommutative Schwarzschild ($\Theta=0.05, \lambda=0$), and noncommutative dS-Schwarzschild ($\Theta=0.05, \lambda=0.3$). Noncommutative corrections produce a maximum temperature, in addition to an extremal point at zero temperature. For $\lambda \neq 0$, a second zero-temperature point occurs in the limiting configuration where the horizon radius coincides with the cosmological horizon}
    \label{figTH}
\end{figure}

Figure~\ref{figTH} shows how noncommutative corrections and the cosmological coupling $\lambda$ alter the temperature as a function of  $r_h$. Unlike the behavior observed in the Schwarzschild case (black curve, corresponding to $\Theta=0$), the modified temperature exhibits a maximum value, followed by a decrease as the radius is reduced.
For the particular case where $\lambda=0$,the temperature vanishes at a finite radius $r_{min}=8\Theta$, which corresponds to the degeneracy of the inner and event horizons of the effective geometry in this case.
For $\lambda \neq 0$, the temperature can also be zero at a larger horizon radius, associated with the event horizon in conjunction with the cosmological horizon. We assume that $\lambda\Theta^{2}$ is sufficiently small, such that we can substitute $r_{min}\sim 8\Theta$ in the corrective term in $3r_{min}-24\Theta-8r_{min}^{4}\Theta\lambda^{2}=0$, in this way, we obtain the following approximation
 \begin{equation}
  r_{min}\approx 8\Theta+\dfrac{8}{3}\left(8\Theta\right)^{4}\Theta \lambda^{2} = 8\Theta\left(1 + \dfrac{4096\Theta^{4}\lambda^{2}}{3}\right).
 \end{equation}
 We can also obtain the approximate minimum mass by substituting the minimum radius found into equation  \eqref{eqM} yielding the following expression: $M_{min}\approx 8\Theta\left(1-128\lambda\Theta^{2}\right)$.
 We now proceed to determine the entropy using the approximate relation, 
\begin{eqnarray}
 S&=&\int \dfrac{dM}{dr_{h}}\frac{dr_{h}}{T_{H}}
 =2\pi\int\left[r_{h}-\dfrac{4\Theta\left(6r_{h}^{2}\lambda+r_{h}^{4}\lambda^{2}-3\right)}{3}
 +\dfrac{16\Theta^{2}\left(9-36r_{h}^{2}\lambda\right)}{9r_{h}}
+ \mathcal{O}(\Theta^2\lambda^2)\right]dr_{h},
 \\
 &=& \pi r_{h}^{2}+8\pi r_{h}\Theta\left(1-\dfrac{2r_{h}^{2}\lambda}{3}-\dfrac{r_{h}^{4}\lambda^{2}}{15}\right)+32\pi\Theta^{2}\ln(r_{h}) 
 - 64\pi r_{h}^{2}\Theta^{2}\lambda + \mathcal{O}(\Theta^2\lambda^2),
\\
&=& \pi r_s^2 + 16\pi \Theta^2 (1 - 4 \lambda r_s^2) - 
 64 \pi r_s^2 \Theta^2 \lambda + 
 \frac{32 \pi r^3_s \Theta\lambda}{15} \left(5 + 2 r_s^2\lambda\right) +  
 32 \pi \Theta^2 \ln r_s + \mathcal{O}(\Theta^2\lambda^2).
\end{eqnarray}
Thus, we have obtained a logarithmic correction term for the entropy. 
For $\Theta=0$, we recover the result for the entropy of the Schwarzschild black hole.

Hence, we can calculate the specific heat capacity for the  noncommutative dS-Schwarzschild black hole using the formula, 
\begin{eqnarray}
 C&=&\dfrac{dM/dr_{h}}{dT_{H}/dr_{h}} 
 =-\dfrac{6\pi r_{h}^{3}\left(3r_{h}-24\Theta-8r_{h}^{4}\Theta\lambda^{2}\right)}{9r_{h}^{2}-48r_{h}\Theta\left(3-3r_{h}^{2}\lambda-2r_{h}^{4}\lambda^{2}\right)}  + \mathcal{O}(\Theta^2),
\\
&=&-\dfrac{6\pi \left(r_s  - {4\Theta} + 8 \lambda\Theta r_s^2 + {4\Theta\lambda^2 r_s^4}/{3} \right)^{3}\left(3r_s - 36 \Theta + 24 \lambda\Theta r_s^2 
- {4\Theta\lambda^2 r_s^4}\right)}{9\left(r_s - {4\Theta} + 8 \lambda\Theta r_s^2 + {4\Theta\lambda^2 r_s^4}/{3}\right)^{2} - 48r_{s}\Theta\left(3-3r_{s}^{2}\lambda-2r_{s}^{4}\lambda^{2}\right)}  + \mathcal{O}(\Theta^2),
\end{eqnarray}
The heat capacity vanishes at the extremal configuration with a small radius 
$r_h=r_{min}\approx 8\Theta\left(1+4096\Theta^{4}\lambda^{2}/3\right)$ and diverges at the point of maximum Hawking temperature.
Thus, a positive heat capacity in the vicinity of this region indicates local thermodynamic stability within the effective description. However,
the definition of a remnant for a noncommutative dS-Schwarzschild black hole, with mass  $M_{min}\approx8\Theta(1-128\lambda\Theta^{2})$, is limited by the fact that the noncommutative expansion in the metric function is truncated. 

\section{Quasinormal modes for the noncommutative dS-Schwarzschild black hole}
\label{secIII}
Quasinormal modes (QNMs) are solutions to the perturbation equations that satisfy specific boundary conditions: purely incoming waves at the event horizon $r_h$ and purely outgoing waves at the cosmological horizon or at spatial infinity~\cite{Berti:2009kk}. In the present case of a de Sitter background, the cosmological horizon $r_c$ acts as a natural outer boundary, so the physically relevant QNMs correspond to perturbations decaying in time while respecting this double-horizon structure. The ordering $r_{\theta} < r_h < r_{c}$ ensures a trapping region between the event and cosmological horizons, where the effective potential exhibits a single barrier.
To analyze the quasinormal modes, we first obtain the effective potential for the metric \eqref{metric1}. The dynamics of a scalar field is governed by the Klein-Gordon equation 
\begin{eqnarray}
\left({\sqrt{-g}}\right)^{-1}\partial_{\mu}\left(\sqrt{-g}g^{\mu\nu}\partial_{\nu}\Psi\right)=0.   
\end{eqnarray}
Using the method of separation of variables, we define an {\it Ansatz} 
\begin{eqnarray}
\Psi_{\omega l m}({\bf r},t)=\frac{{\cal R}_{\omega l}(r)}{r}Y_{lm}(\theta,\phi)e^{-i\omega t},
\end{eqnarray}
where $ \omega $ is the frequency and $Y_{lm}(\theta,\phi)$ are the spherical harmonics. In this way, using the metric function $f(r)$ defined in \eqref{fuc_metric} we can find the following equation in terms of $ {\cal R}_{\omega l}(r) $  
\begin{eqnarray}
\label{eqrad}
f(r)\dfrac{d}{dr}\left[f(r)\dfrac{d{\cal R}_{\omega l}(r)}{dr} \right] +\left[ \omega^2 -V_{eff} \right]{\cal R}_{\omega l}(r)=0,
\end{eqnarray}
with the effective potential given by
\begin{eqnarray}
V_{eff}=\frac{f(r)}{r^2}\left[rf'(r)+l(l+1)\right].
\label{Veff}
\end{eqnarray}
We can write the equation \eqref{eqrad} as a Schr\"odinger-type equation. In fact, by taking a new variable substitution $d/dr_{*} = f(r)d/dr$, well-known as tortoise coordinate, we find the equation
\begin{eqnarray}
\dfrac{d^2{\cal R}_{\omega l}}{dr_{*}^2}  +\left[ \omega^2 - V_{eff}(r_{*}) \right]{\cal R}_{\omega l}=0.
\label{eqRtot}
\end{eqnarray}
The solution is rewritten considering only purely ingoing waves at the horizon and purely outgoing waves at the cosmological horizon, in such form
\begin{equation}
\mathcal{R}_{\omega l}  \sim 
\begin{cases}
e^{- i\omega r_{*}},& r_{*} \to -\infty \quad (r \to r_{h}), \\[4pt] 
e^{+ i\omega r_{*}},& r_{*} \to +\infty \quad (r \to r_{c}),
\end{cases}
\label{condQNM}
\end{equation}

assuming that ($r_{*} \to -\infty$) at the event horizon and ($r_{*} \to +\infty$) at the cosmological horizon.

\subsection{WKB approximation}
\begin{figure}[!htb]
 \centering
 \subfigure{\includegraphics[scale=0.4]{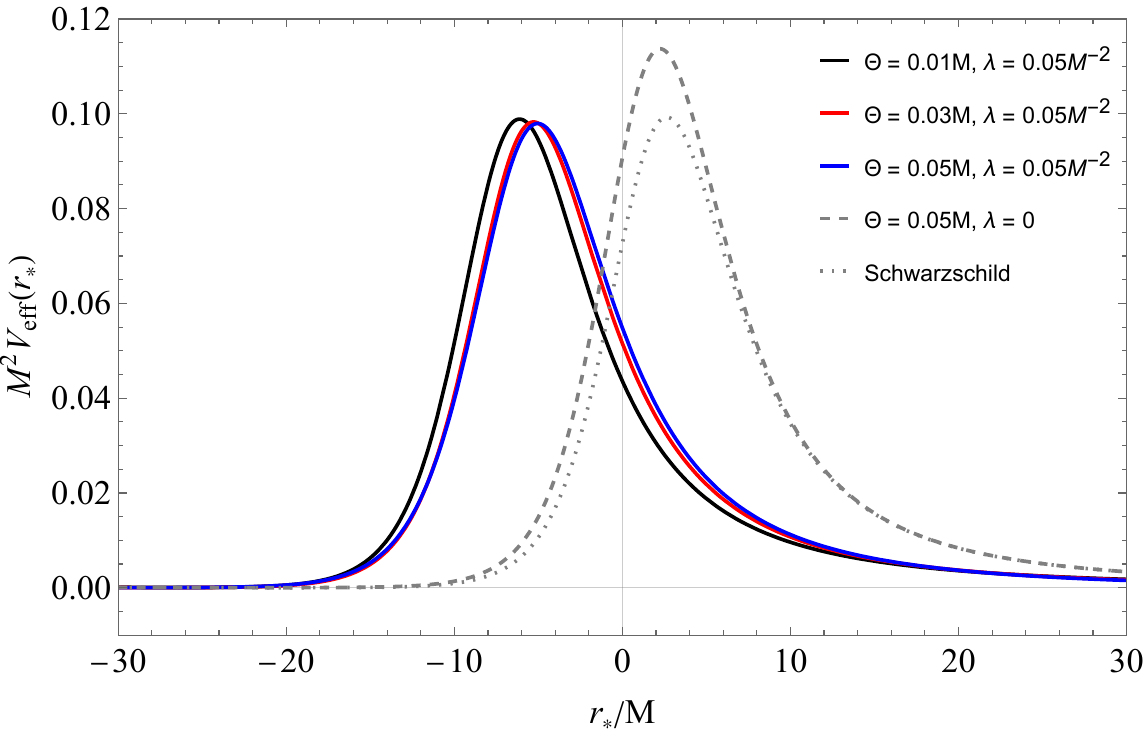}\label{Pot_lamb005}}
\quad
 \subfigure{\includegraphics[scale=0.4]{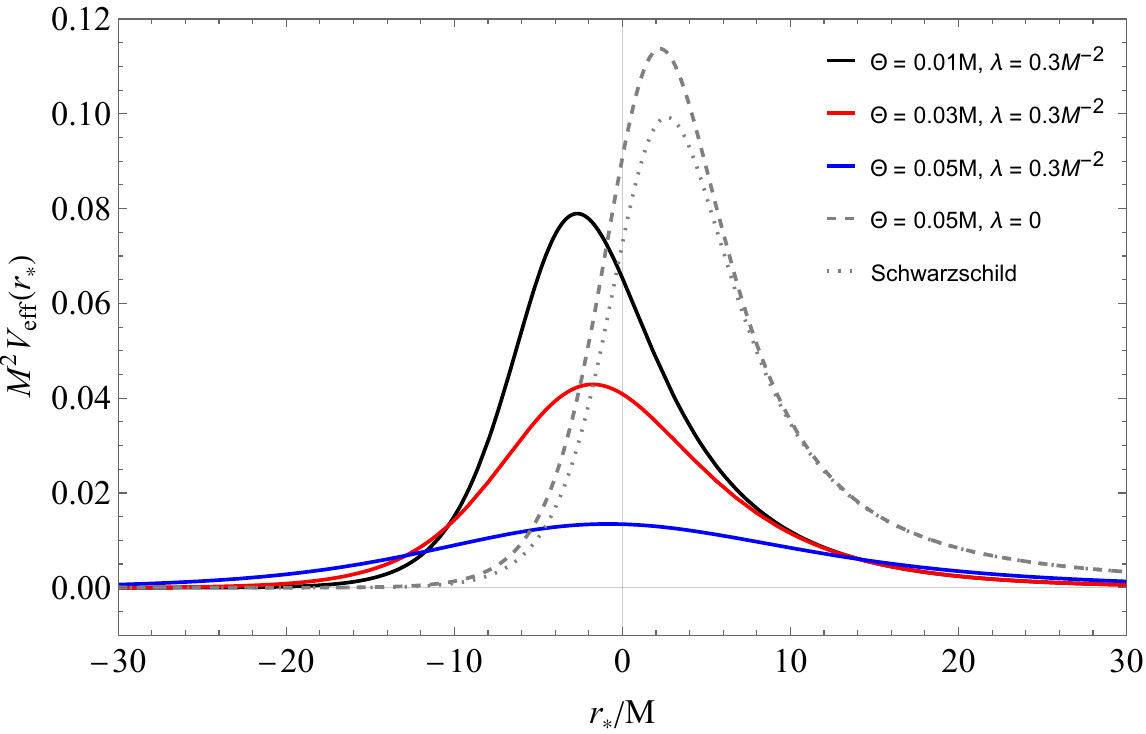}\label{Pot_lamb03}}
 \caption{\footnotesize{Effective potential as a function of the tortoise coordinate $r_{*}/M$ with $l=1$, for (a) $\lambda=0.05M^{-2}$ and (b) $\lambda=0.3M^{-2}$. The solid curves correspond to different values of $\Theta/M$, while the dashed and dotted curves represent the noncommutative Schwarzschild configuration $\Theta=0.05M, \lambda=0$ and the Schwarzschild standard solution, respectively.}}
  \label{Potential}
\end{figure}

We employ the WKB (Wentzel–Kramers–Brillouin) approximation, a widely used semianalytic technique that provides reliable results for effective potentials with a single peak, such as $V_{\text{eff}}$. A comprehensive review of higher-order WKB methods can be found in~\citep{Konoplya:2019hlu, Matyjasek:2026yiu}. Specifically, we use the sixth-order WKB approach, introduced by Konoplya~\citep{Konoplya:2003ii}. The method is summarized by the formula
\begin{eqnarray}
\dfrac{i\left(\omega_{n}^{2} - V_{0}\right)}{\sqrt{-2V''_{0}}} -\sum_{j=2}^{6} \Omega_{j} = n + \dfrac{1}{2},
\end{eqnarray}
where $V_{0}$ is the maximum of the effective potential in the tortoise coordinate $r_{*}$, $V''_{0} \equiv d^2V/dx^2$ evaluated at the peak, and $\Omega_{j}$ are the higher-order correction terms. The integer $n = 0, 1, 2, \dots$ labels the overtone number, with $n=0$ corresponding to the fundamental mode. The quasinormal frequencies $\omega_{n}$ are generally complex: the real part governs the oscillation frequency, while the imaginary part (negative) determines the damping rate. 
Figure~\ref{Potential} illustrates the effective potential as a function of the tortoise coordinate, considering two values of the cosmological coupling $\lambda M^{2}=0.05$ and $0.3M^{-2}$, and different values of the noncommutative parameter $\Theta/M$. For comparison, we include the noncommutative Schwarzschild potential with $\lambda = 0$ and $\Theta = 0.05M$ and the standard Schwarzschild potential.
For $\lambda= 0.05M^{-2}$, the height of the potential barrier increases slightly with the noncommutative parameter. However, a qualitatively different behavior is observed for $\lambda= 0.3M^{-2}$, where increasing $\Theta$ leads to a reduction in the barrier height; this shows a competition between the noncommutative corrections and the effective cosmological contribution. In particular, we see that noncommutative Schwarzschild (gray dashed curve) exhibits a higher potential barrier than the standard Schwarzschild case (gray dotted curve), while the introduction of a non-zero cosmological coupling generally reduces the barrier within the investigated parameter range.

 Tables~\ref{tab_qf} present the quasinormal frequencies for angular quantum numbers $l = 1,2$ and $l = 3$. We consider three values of the coupling parameter $\lambda = 0, 0.05M^{-2}, 0.3M^{-2}$ and several values of the noncommutative parameter $\Theta$ up to the upper bound $\Theta_c \approx 0.06148M$ (for $\lambda M^2 = 0.3$). We consider the fundamental mode and the first two overtones ($n = 0,1,2$), for $\lambda=0.05M^{-2}$, the real part shows a relatively small increase with respect to $\Theta$ and its corresponding value of $n$, while the magnitude of the imaginary part decreases considerably, indicating a slower decay of the scalar perturbations. A different behavior is observed for $\lambda=0.3M^{-2}$, both the real part and the magnitude of the imaginary part decrease as $\Theta$ increases. All calculated frequencies have negative imaginary parts, which indicates damped oscillations, that is, stability within the range of parameters analyzed.

\begin{figure}[!htb]
 \centering
 \subfigure[]{\includegraphics[scale=0.45]{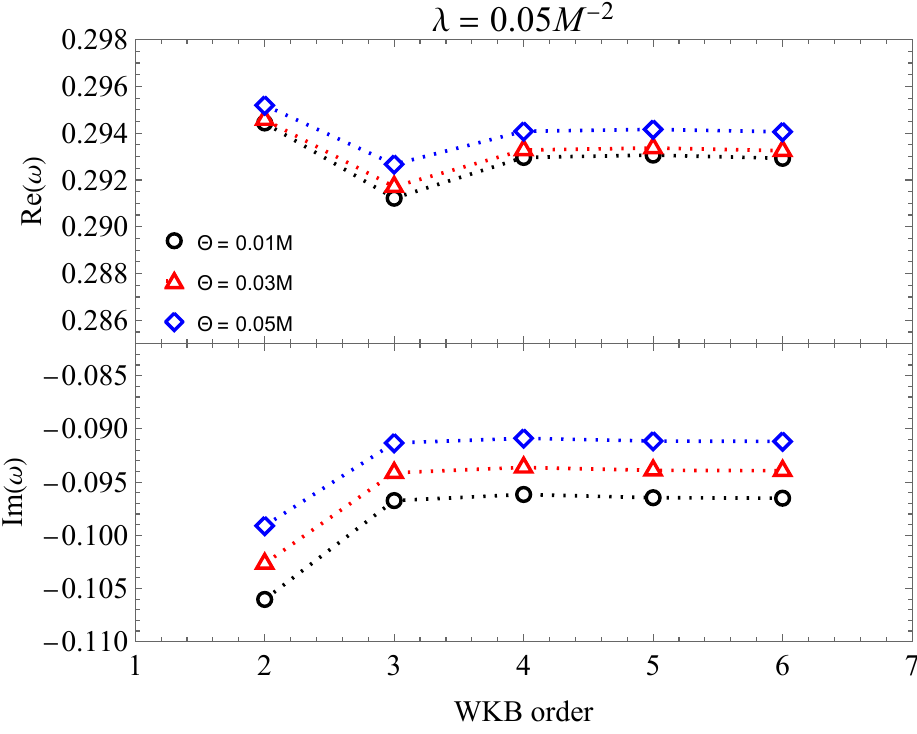}\label{ordemWKBlamb005}}
\qquad
 \subfigure[]{\includegraphics[scale=0.45]{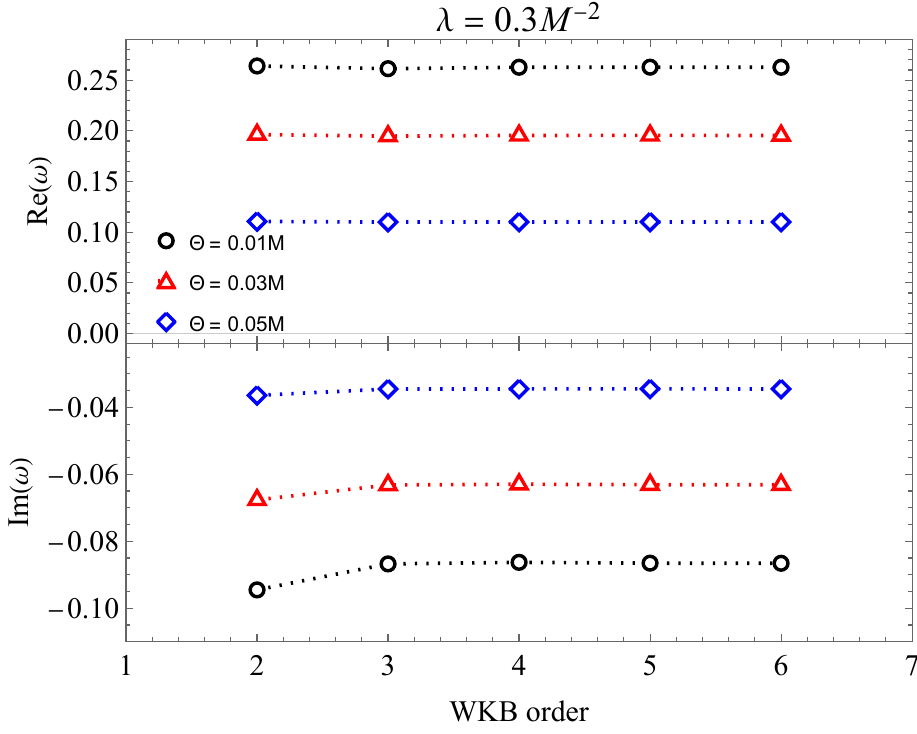}\label{ordemWKBlamb03}}
 \caption{\footnotesize{Behavior of the real and imaginary parts of the quasinormal frequencies as a function of the WKB expansion order, from the second to the sixth order, for $\lambda=0.05M^{-2}$ and $\lambda=0.3M^{-2}$, assuming $l=1$. The three curves correspond to different combinations of the noncommutative parameter $\Theta$.}}
  \label{EvOrd}
\end{figure}

 Fig.~\ref{EvOrd}, shows the behavior of the real and imaginary parts of the quasinormal frequencies as a function of the WKB order (from the second to the sixth order) for two specific cases of the cosmological parameter, $\lambda=0.05M^{-2}$ and $\lambda=0.3M^{-2}$. The quasinormal frequencies vary mainly between the second and fourth WKB orders. For the parameters considered, the differences between the results from the fourth to the sixth order are small. Although this behavior does not necessarily guarantee greater precision, it indicates a reduced sensitivity to the WKB order.

\begin{table}[h!]
	\begin{footnotesize}
	\begin{center}
	\caption{\footnotesize{Quasinormal frequencies.}} 
	\label{tab_qf}	
	\begin{tabular}{|c|c||c||c|c|c|c}
	\hline
 $ \lambda M^{2}  $ & $\Theta/M $  & $n$ &  $l=1$ &   $l=2$ &  $l=3$  \\
	\hline
	\multirow{12}{*}{$ 0 $} &\multirow{3}{*}{$ 0 $}  & 0 & $0.29291 - 0.0977616i$ & $0.483642 - 0.0967661i$ & $0.675366 - 0.0965006i$  \\
                                              &                                         & 1 &                                         & $0.463847 - 0.2956270i$ & $0.660671 - 0.292288i$   \\
                                              &                                         & 2 &                                         &                                          & $0.633591 - 0.496011i$   \\\cline{2-6}

& \multirow{3}{*}{$ 0.01 $} & 0 & $0.296989 - 0.0981503i$ & $0.490316 - 0.0971762i$ & $0.684664 - 0.0969145i$  \\
&                                              & 1 &                                           & $0.470841 - 0.2967630i$ & $0.670206 - 0.293482i$  \\
&                                              & 2 &                                           &                                          & $0.643566 - 0.497841i$ \\\cline{2-6}
 
& \multirow{3}{*}{$ 0.03 $} & 0 & $0.305950 - 0.0988370i$ & $0.504983 - 0.0979088i$ & $0.705099 - 0.0976566i$  \\
&                                              & 1 &                                           & $0.486269 - 0.2987360i$ & $0.691205 - 0.295593i$  \\
&                                              & 2 &                                           &                                          & $0.665608 - 0.500976i$ \\\cline{2-6}
 
& \multirow{3}{*}{$ 0.05 $} & 0 & $0.31624 - 0.0993107i$ & $0.521842 - 0.0984359i$ & $0.728594 - 0.0981967i$  \\
&                                              & 1 &                                         & $0.504088 - 0.3000220i$  & $0.715414 - 0.297060i$  \\
&                                              & 2 &                                         &                                          & $0.691124 - 0.502924i$  \\
	\hline
	\hline
\multirow{9}{*}{$ 0.05 $} &\multirow{3}{*}{$ 0.01 $}  & 0 & $0.292925 - 0.0965158i$ & $0.483823 - 0.0955466i$ & $0.675686 - 0.0952856i$  \\
                                             &                                              & 1 &                                           & $0.464781 - 0.2917230i$ & $0.661552 - 0.288517i$   \\
                                             &                                              & 2 &                                           &                                          & $0.635477 - 0.489327i$   \\\cline{2-6}

& \multirow{3}{*}{$ 0.03 $} & 0 & $0.29325 - 0.0939329i$ & $0.484675 - 0.0930163i$ & $0.677011 - 0.0927658i$  \\
&                                              & 1 &                                         & $0.467171 - 0.2836410i$  & $0.664019 - 0.280704i$  \\
&                                              & 2 &                                        &                                           & $0.640001 - 0.475503i$ \\\cline{2-6}
 
& \multirow{3}{*}{$ 0.05 $} & 0 & $0.294057 - 0.0911788i$ & $0.486336 - 0.0903176i$ & $0.679466 - 0.0900803i$  \\
&                                              & 1 &                                          & $0.470414 - 0.2750440i$ & $0.667652 - 0.272388i$  \\
&                                              & 2 &                                          &                                          & $0.645757 - 0.460821i$  \\
 	\hline
	\hline
\multirow{9}{*}{$ 0.30 $} &\multirow{3}{*}{$ 0.01 $}  & 0 & $0.262688 - 0.0865818i$ & $0.436372 - 0.0851459i$ & $0.610527 - 0.0847378i$  \\
                                             &                                              & 1 &                                           & $0.421323 - 0.2589700i$ & $0.599247 - 0.256113i$   \\
                                             &                                              & 2 &                                           &                                           & $0.578011 - 0.433061i$   \\\cline{2-6}

& \multirow{3}{*}{$ 0.03 $} & 0 & $0.195451 - 0.0631292i$ & $0.330418 - 0.061182i$ & $0.464587 - 0.0606568i$  \\
&                                              & 1 &                                          & $0.323227 - 0.184809 i$ & $0.459039 - 0.182669i$  \\
&                                              & 2 &                                          &                                         & $0.448259 - 0.306779i$ \\\cline{2-6}
 
& \multirow{3}{*}{$ 0.05 $} & 0 & $0.110113 - 0.0344971i$ & $0.191872 - 0.0333883i$ & $0.271742 - 0.0331266i$  \\
&                                              & 1 &                                          & $0.189941 - 0.1004270i$ & $0.270335 - 0.0994855i$  \\
&                                              & 2 &                                          &   & $0.267538 - 0.1661700i$  \\
 	\hline
 	\end{tabular}
	\end{center}
	\end{footnotesize}
\end{table}

\begin{figure}[htbp]
 \centering
\subfigure[]{\includegraphics[width=.45\textwidth]{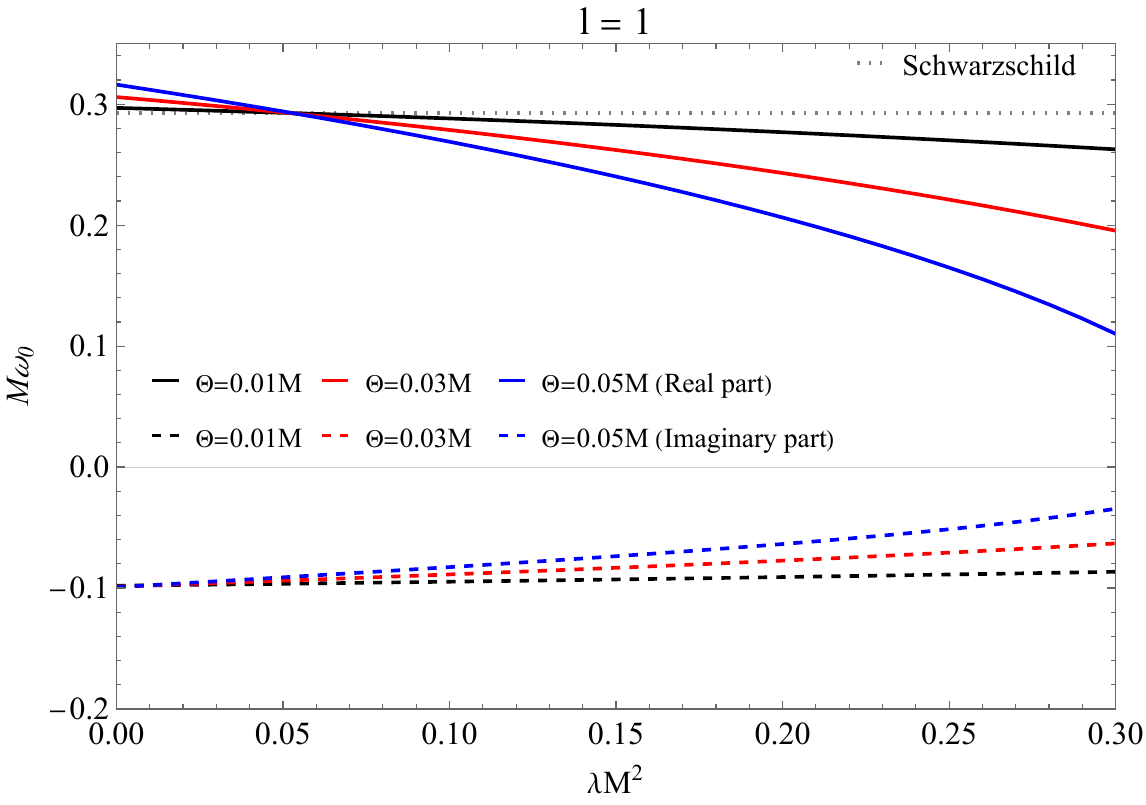}\label{freql1}}
 \subfigure[]{\includegraphics[width=.45\textwidth]{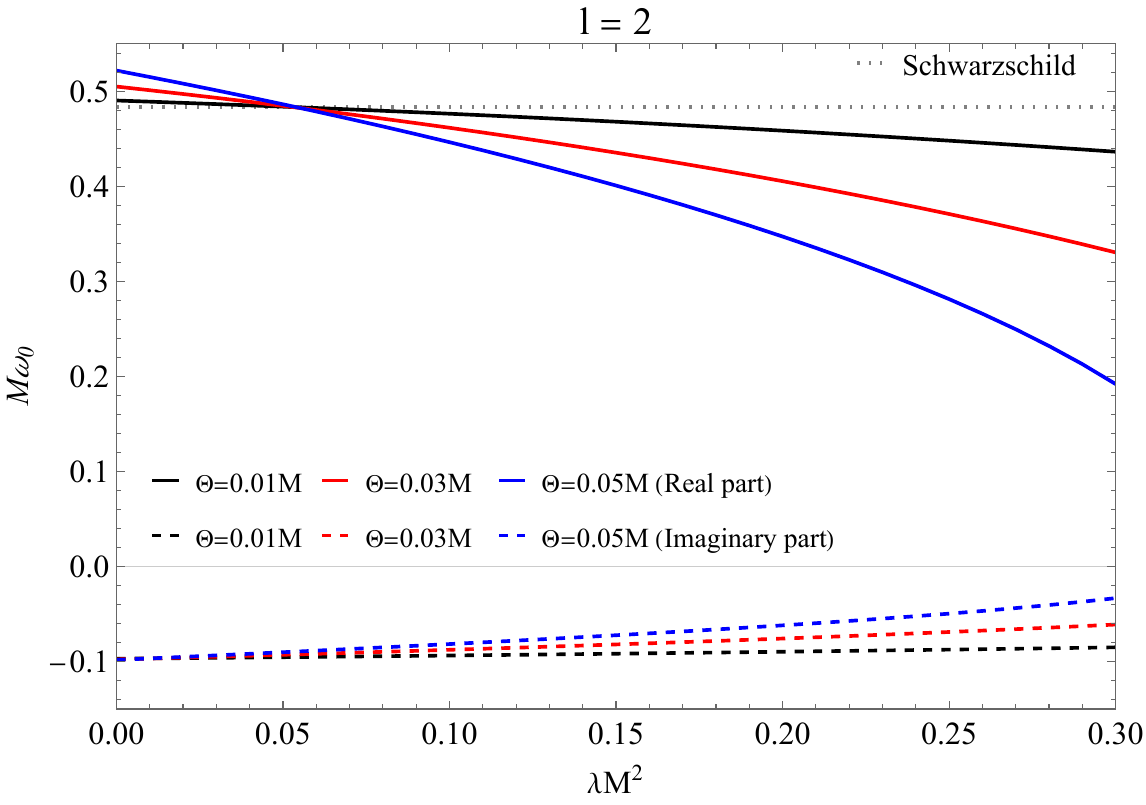}\label{freql2}}
  \caption{\footnotesize{Quasinormal frequency $\omega_{n}$ for the fundamental number $n=0$, as a function of $\lambda M^{2}$, for different values of  $\Theta$. In panel (a) ($l=1$) and (b) ($l=2$), the horizontal dotted lines represent the corresponding Schwarzschild value.}}
 \label{plotfreql}
\end{figure}

Fig.~\ref{plotfreql}, shows the behavior of the quasinormal frequency for the fundamental mode ($n=0$) for different values of $\Theta$, considering the multipole numbers $l=1$ and $l=2$. For both multipole numbers, as the parameter $\lambda$ increases, the real part of the quasinormal frequencies decreases, indicating a reduction in the oscillation frequency of the scalar perturbations, an effect that becomes more pronounced for larger values of $\Theta$. The change in the ordering of the curves associated with different values of $\Theta$, at $\lambda=0$, larger values of $\Theta$ result in higher oscillation frequencies, but this behavior reverses as $\lambda$ increases.
For the imaginary part, the results show that its magnitude generally decreases as $\lambda$ increases, indicating longer damping times.

\section{Geodesics and Shadow}
\label{secIV}

We can find the geodesics of the metric \eqref{metric1}, considering the following Lagrangian density 
\begin{equation}
\mathcal{L}\equiv\frac{1}{2}g_{\mu\nu}\dot{x}^{\mu}\dot{x}^{\nu},
\end{equation}
where the dot denotes differentiation with respect to the affine parameter.
Now, applying the line element \eqref{metric1}, we have 
\begin{equation}
2\mathcal{L}=f(r)\dot{t}^{2}-\dfrac{\dot{r}^{2}}{f(r)}-r^{2}\left(\dot{\theta}^{2}+\sin^{2}\theta\dot{\phi}^{2}\right).\label{elidot}
\end{equation}

For simplicity, we restrict the motion to the equatorial plane by setting $\theta=\pi/2$. The Hamilton-Jacobi equation yields the constants of motion 
\begin{equation}
E=f(r)\dot{t},\qquad\quad L=r^{2}\dot{\phi},\label{EL}
\end{equation}
where $E$ and $L$ are the constants corresponding to energy and
angular momentum, respectively. For a null geodesic, we have $g_{\mu\nu}\dot{x}^{\mu}\dot{x}^{\nu}=0$,
and we can find the following expression 
\begin{equation}
\dot{r}^{2}+\mathcal{V}(r)=0,\qquad \mathcal{V}(r)=f(r)\dfrac{L^{2}}{r^{2}}-E^{2}.\label{eqEner}
\end{equation}
 
\begin{figure}[htbp]
 \centering
\includegraphics[width=.45\textwidth]{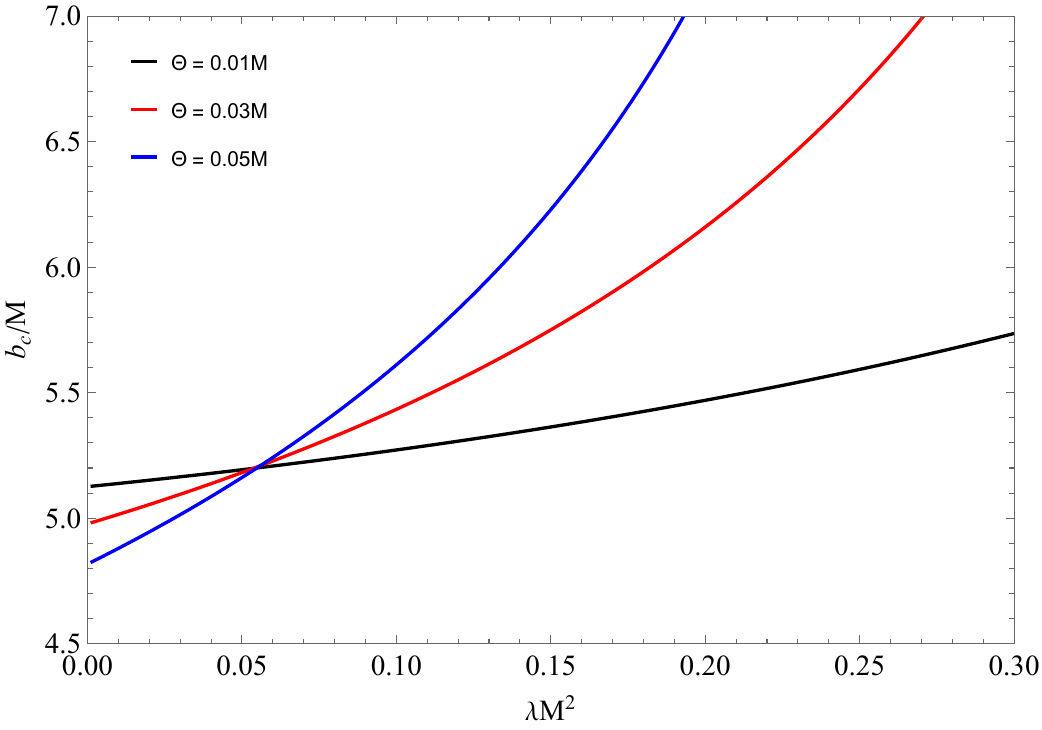}
\caption{\footnotesize{Critical impact parameter $b_{c}/M$ as a function of the cosmological parameter $\lambda M^2$, for several values of the noncommutative parameter $\Theta=0.01M, 0.03M, 0.05M$. The curves increase monotonically with $\lambda$and exhibit pairwise intersections near $\lambda M^2\simeq0.06$, indicating a reversal in the dependence of $b_{c}$ on $\Theta$.}}
\label{bc}
\end{figure}

Circular photon orbits satisfy the critical conditions: (i) $\mathcal{V}(r_{ph})=0$ and (ii) $d\mathcal{V}(r)/dr\big|_{r=r_{ph}}=0$. Introducing the impact parameter $b=L/E$, we obtain the system 
\begin{eqnarray}
2f(r_{ph})-r_{ph}f'(r_{ph})=0\qquad \text{and} \qquad b_{c}^{2}=\dfrac{r_{ph}^{2}}{f(r_{ph})}.
\end{eqnarray}
where $r_{ph}$ is the radius of the photon sphere (circular null geodesic), and $b_{c}$ is the critical impact parameter. 
Solving the equations using the metric function \eqref{fuc_metric1}, we obtain the critical radius and the critical impact parameter

\begin{eqnarray}
r_{ph} &=&\dfrac{3M+\sqrt{9M^{2}-64M\Theta\left(1-16M\Theta \lambda\right)}}{2\left(1-16M\Theta \lambda\right)}\approx  3M + 8\Theta\left(-\dfrac{2}{3} + 6M^{2}\lambda\right) + \dots ,  
\label{eqrph}
\end{eqnarray}
\begin{eqnarray}
b_{c} &=& \dfrac{\sqrt{3} r_{ph}^{2}}{\sqrt{3r_{ph}^{2}- 6r_{ph} M + 24M\Theta - 8r_{ph}^{2} M \Theta \lambda\left(6+r_{ph}^{2}\lambda\right)}}\approx  3\sqrt{3}M + 4\sqrt{3}\Theta\left[-1 + 9M^{2}\lambda(2+3M^{2}\lambda)\right] + \dots \,.
\label{eqbc}
\end{eqnarray}
These results show how the noncommutative parameter $\Theta$ and the coupling $\lambda$ modify the photon sphere. 
Figure~\ref{bc} shows the behavior of the critical impact parameter as a function of the cosmological parameter $\lambda$ for different values of the noncommutative parameter $\Theta$. In all cases, $b_{c}$ increases with $\lambda$, however, the influence of non-commutativity depends on the cosmological parameter. For small values of $\lambda$, an increase in $\Theta$ leads to a decrease in the critical impact parameter, whereas the opposite behavior is observed for sufficiently large values of  $\lambda$. The curves intersect within a narrow range around ($\lambda M^{2} \approx 0.06$), indicating a reversal in the dependence of the critical impact parameter on the noncommutative parameter. This behavior can be understood from the equation \ref{eqbc}, since the coefficient of the first-order correction in $\Theta$ changes sign as $\lambda$ increases.

\begin{figure}[htbp]
 \centering
\subfigure[]{\includegraphics[width=.25\textwidth]{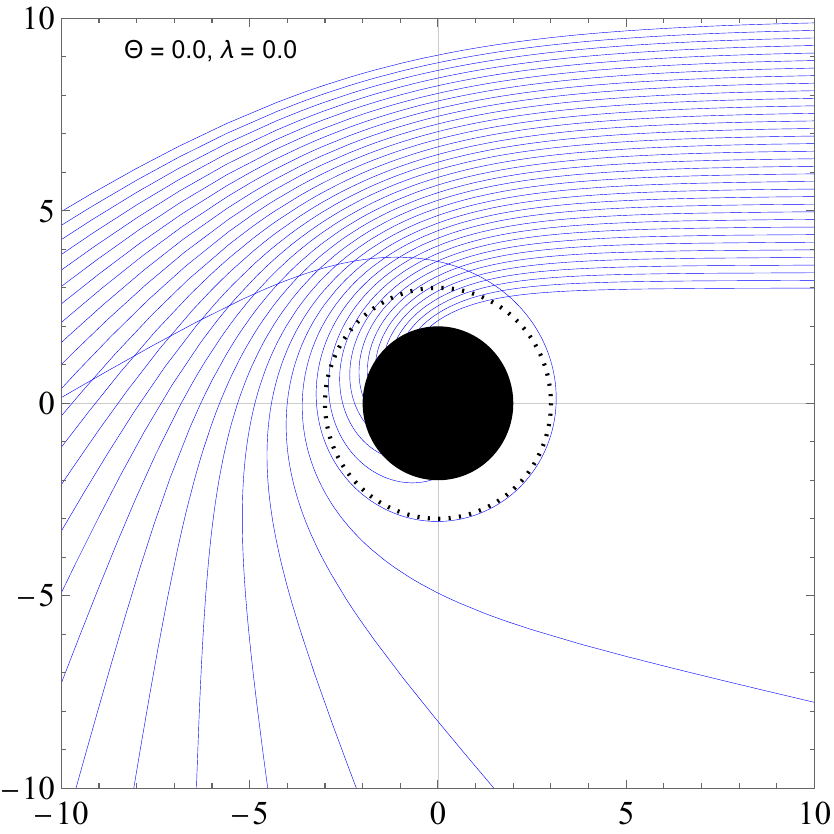}\label{geo1}}
\subfigure[]{\includegraphics[width=.25\textwidth]{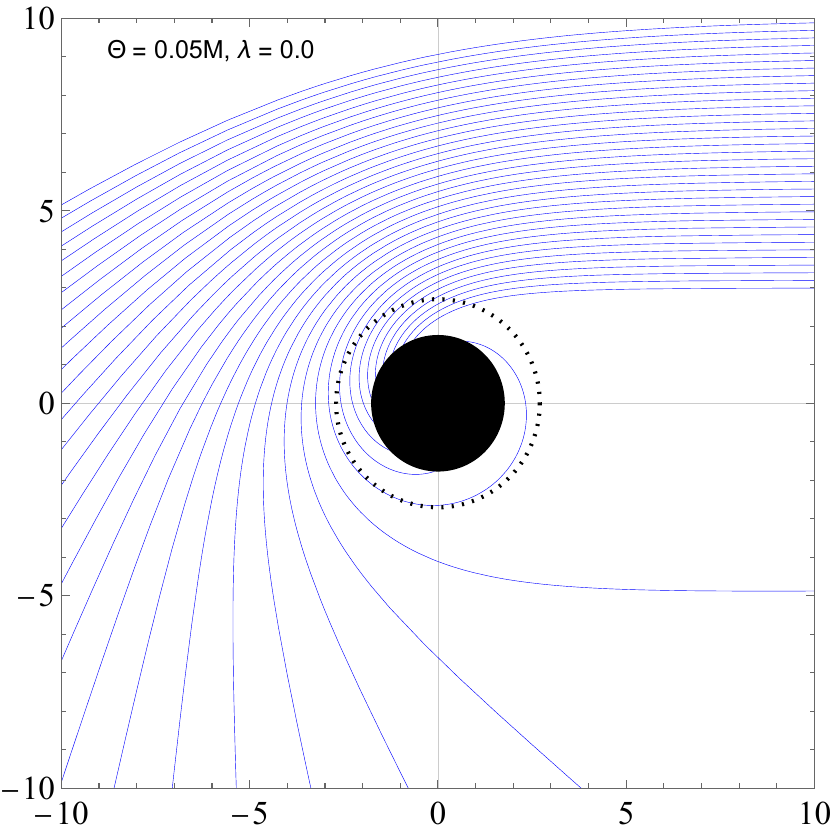}\label{geo2}}
\subfigure[]{\includegraphics[width=.25\textwidth]{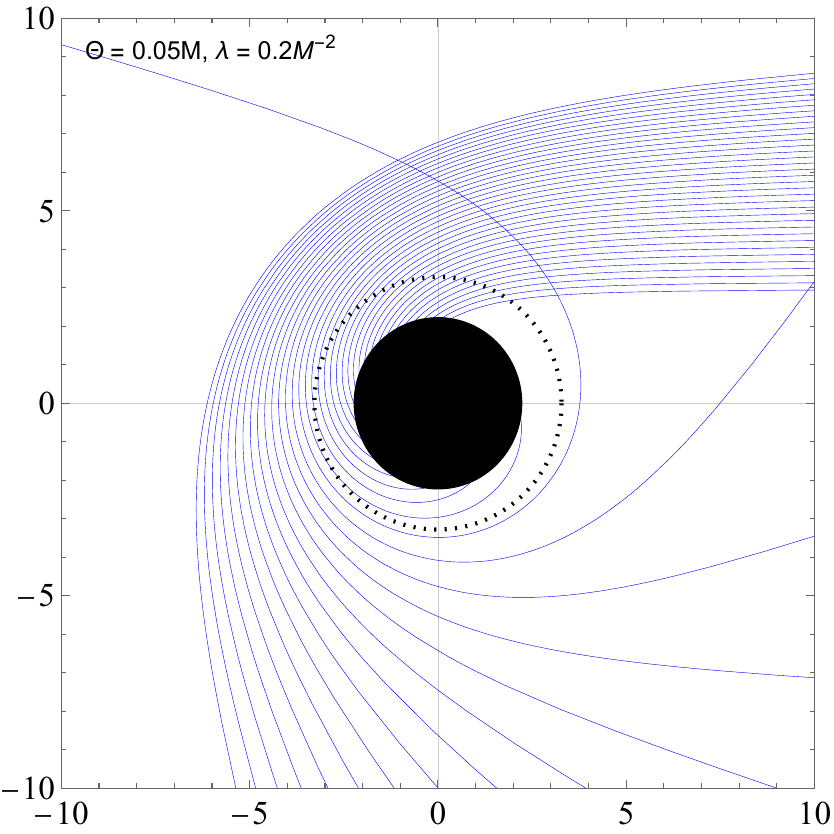}\label{geo3}}
  \caption{\footnotesize{Null geodesic trajectories for three spacetime configurations: (a) Schwarzschild $\Theta=\lambda=0$; (b) noncommutative Schwarzschild ($\Theta=0.05M, \lambda=0$); and (c) noncommutative dS-Schwarzschild ($\Theta=0.05M, \lambda =0.2M^{-2}$). The blue curves represent photon trajectories, with the same set of impact parameters used in each panel. The black region indicates the black hole, while the dashed circle marks the photon sphere.}}
 \label{geod}
\end{figure}

Fig.~\ref{geod}, illustrates the null geodesic trajectories for various values of $b$. The critical impact parameter $b_{c}$ together with the radial position of the observer defines the black hole shadow boundary, as we will see in the next section, and the radius of the photon sphere $r_{ph}$ indicated by the outer dashed circle in the figure. We can see that the parameter $\lambda$ increases the absorption area.

\subsection{Eikonal approximation}
In the eikonal limit, corresponding to high multipole numbers $l\gg 1$, the effective potential defined earlier in equation \eqref{Veff} takes an approximate form
\begin{equation}
V_{\mathrm{eff}}(r)
\simeq l(l+1)\frac{f(r)}{r^2}.
\end{equation}
In this regime, the maximum of the effective potential is closely related to the unstable circular null geodesics of the background spacetime. The critical radius $r_{ph}$ is determined by equation \eqref{eqrph}. In the eikonal limit, the quasinormal frequencies are related to the properties of the corresponding unstable circular null orbit, as determined by \cite{Cardoso:2008bp}
\begin{equation}
\omega_{ln}^{\mathrm{eik}} \simeq \left(l+\frac{1}{2}\right)\Omega_{c} -i\left(n+\frac{1}{2}\right)\lambda_{L}, \qquad n=0,1,2,\ldots
\label{qnm_eikonal}
\end{equation}
where $\Omega_c$ denotes the angular frequency of the circular null orbit and $\lambda_L$ is the corresponding Lyapunov exponent.
These quantities are defined by
\begin{equation}
\Omega_c=\frac{\sqrt{f(r_{ph})}}{r_{ph}},
\label{Omega_c}
\end{equation}
and
\begin{equation}
\lambda_L=\sqrt{\frac{f(r_{ph})}{2r_{ph}^2}\left[2f(r_{ph})-r_{ph}^2f''(r_{ph})\right]}.
\label{Lyapunov}
\end{equation}
For the present geometry, the Lyapunov exponent can be expressed as
\begin{equation}
\lambda_L=\Omega_c \sqrt{1-16M\Theta\lambda -\frac{16M\Theta}{r_{ph}^2}}.
\label{Lyapunov_explicit}
\end{equation}
Consequently, the ratio between the Lyapunov exponent and the orbital frequency becomes
\begin{equation}
\frac{\lambda_L}{\Omega_c}=\sqrt{1-16M\Theta\lambda-\frac{16M\Theta}{r_{ph}^2}}.
\label{ratio_eikonal}
\end{equation}

\begin{figure}[htbp]
 \centering
\subfigure[]{\includegraphics[width=.45\textwidth]{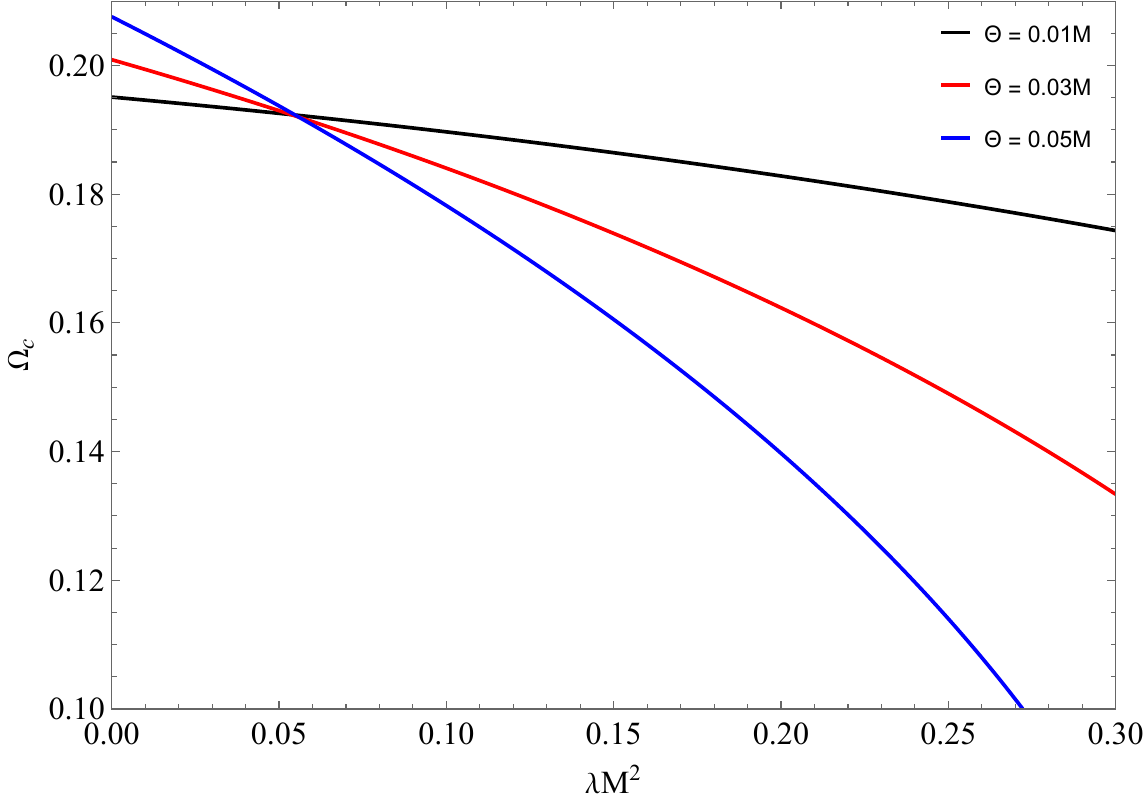}\label{plotOmega}}
 \quad
 \subfigure[]{\includegraphics[width=.45\textwidth]{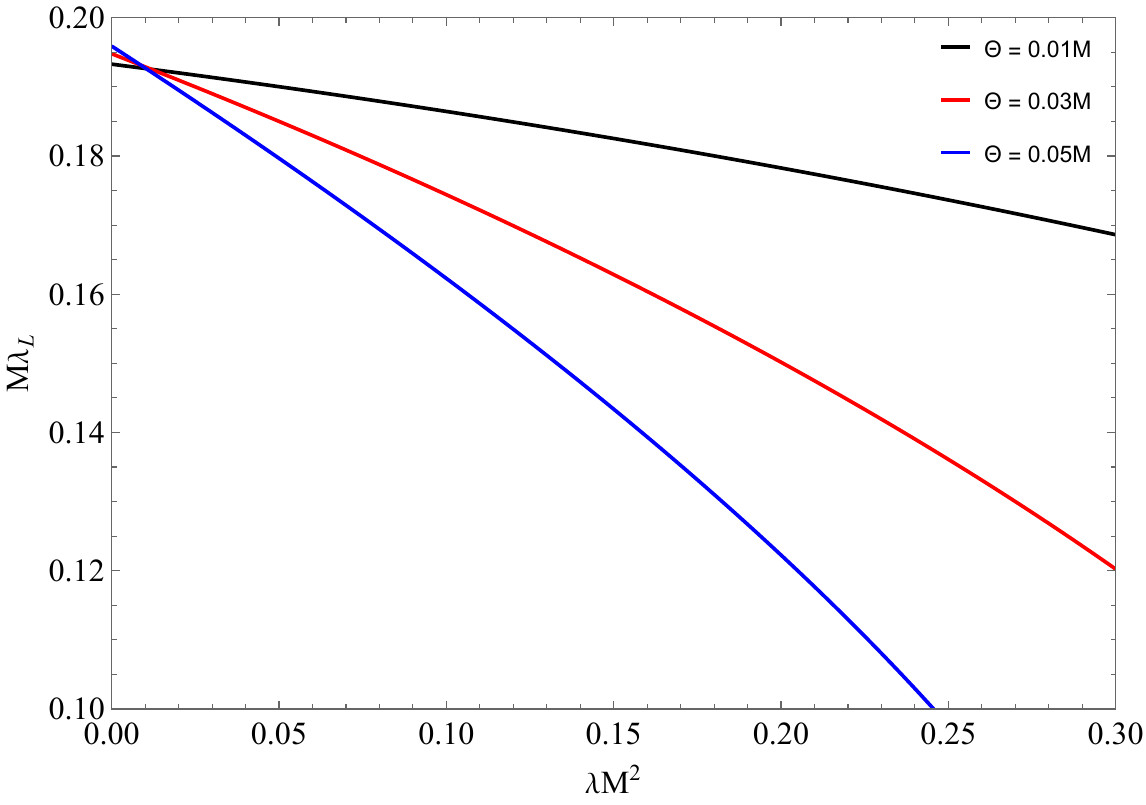}\label{plotLyapunov}}
  \caption{\footnotesize{Behavior of the angular frequency $\Omega_{c}$ (a) and the Lyapunov exponent $\lambda_{L}$ (b) as a function of the coupling parameter $\lambda M^{2}$ for different values of $\Theta/M$. While $\Omega_{c}$ exhibits a reversal in its dependence on the noncommutative parameter near $\lambda M^{2} \simeq 0.06$, the Lyapunov exponent decreases as $\Theta$ increases throughout the entire range investigated.}}
 \label{plotLyapuOmega}
\end{figure}

This relation characterizes the instability of the circular null orbit relative to its orbital frequency. In particular, the real part of the eikonal quasinormal frequencies is governed by $\Omega_{c}$, whereas the imaginary part is controlled by $\lambda_L$, which determines the exponential decay rate of the perturbations.
Figure~\ref{plotLyapuOmega} illustrates the behavior of $\Omega_{c}$ and $\lambda_L$ as functions of $\lambda M^{2}$. Both quantities decrease monotonically as the cosmological parameter increases, however, their dependence on $\Theta$ exhibits distinct characteristics. Specifically, for the angular frequency, the ordering of the curves changes near $\lambda \simeq 0.06M^{-2}$. For smaller values of $\lambda$, an increase in $\Theta$ raises the angular frequency, whereas the opposite behavior is observed beyond this crossing point. This same pattern appears in the real part of the fundamental quasinormal frequencies, providing a geometric interpretation of the results via the eikonal correspondence.

Conversely, the Lyapunov exponent in \ref{plotLyapunov} decreases with both $\lambda M^{2}$ and $\Theta/M$. This indicates a reduction in the instability rate of circular null geodesics and is qualitatively consistent with the lower damping rates observed in the quasinormal frequencies.

\begin{figure}[htbp]
 \centering
\subfigure[]{\includegraphics[width=.45\textwidth]{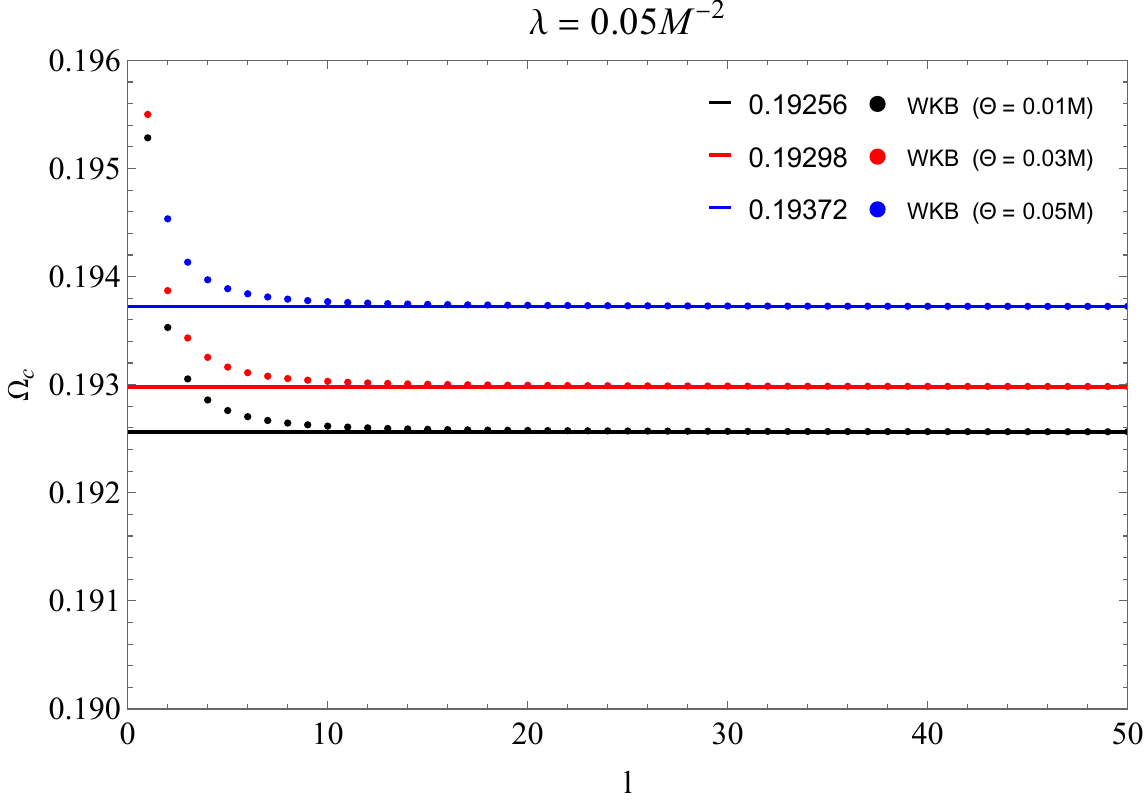}\label{OmegaC_lambda005}}
 \quad
 \subfigure[]{\includegraphics[width=.45\textwidth]{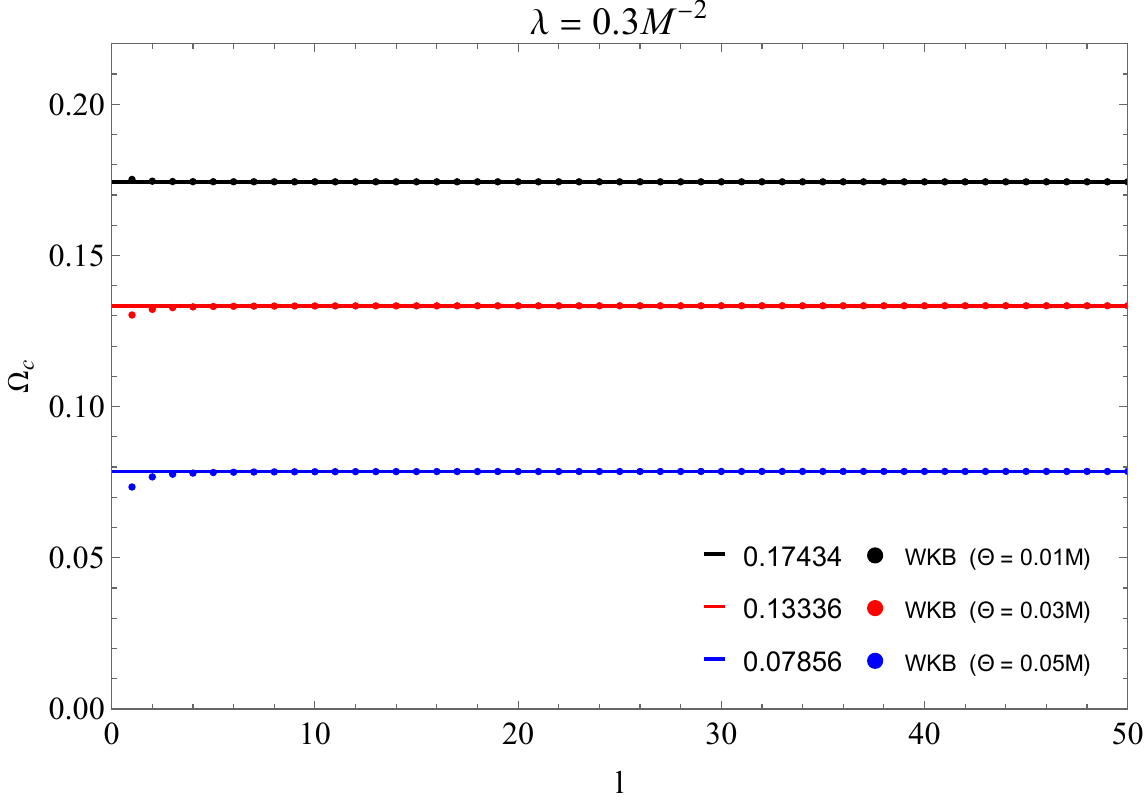}\label{OmegaC_lambda012}}
  \caption{\footnotesize{In both panels, we show the behavior of the angular frequency for different values of the non-commutativity parameter and the cosmological parameter. The horizontal lines correspond to the values obtained from equation \eqref{Omega_c}, compared with the results derived using the WKB approximation, assuming the fundamental overtone $n=0$.}}
 \label{plotOmega_c}
\end{figure}

In Fig. \ref{plotOmega_c}, we compare the result obtained for the angular frequency in \eqref{Omega_c} with the results derived from the real part of the quasinormal frequency using the WKB approximation.  We employ the relation $\Omega_{c} = Re(\omega_{QNM})/(l+1/2)$, considering the limit $l>>1$. It can be observed that the values obtained via the sixth-order WKB method indeed converge toward the corresponding $\Omega_{c}$ values as $l$ increases. Furthermore, the dependence of the angular frequency on the noncommutative parameter varies according to the cosmological coupling. For $\lambda M^{2} = 0.05$, an increase in $\Theta$ leads to an increase in $\Omega_{c}$, while for $\lambda M^{2} = 0.3$, the angular frequency decreases as $\Theta$ increases.
As shown in the results of Figure~\ref{plotOmega_c}, that the eikonal approximation is strictly valid for high multipole numbers and a fixed overtone number. Therefore, these predictions are limited as quantitative estimates for high-order multipoles $l$. The eikonal correspondence provides an independent geometrical framework to understand the influence of the model parameters on the oscillation frequencies and damping rates.

\subsection{Shadow}

\begin{figure}[htbp]
 \centering
\subfigure[]{\includegraphics[width=.45\textwidth]{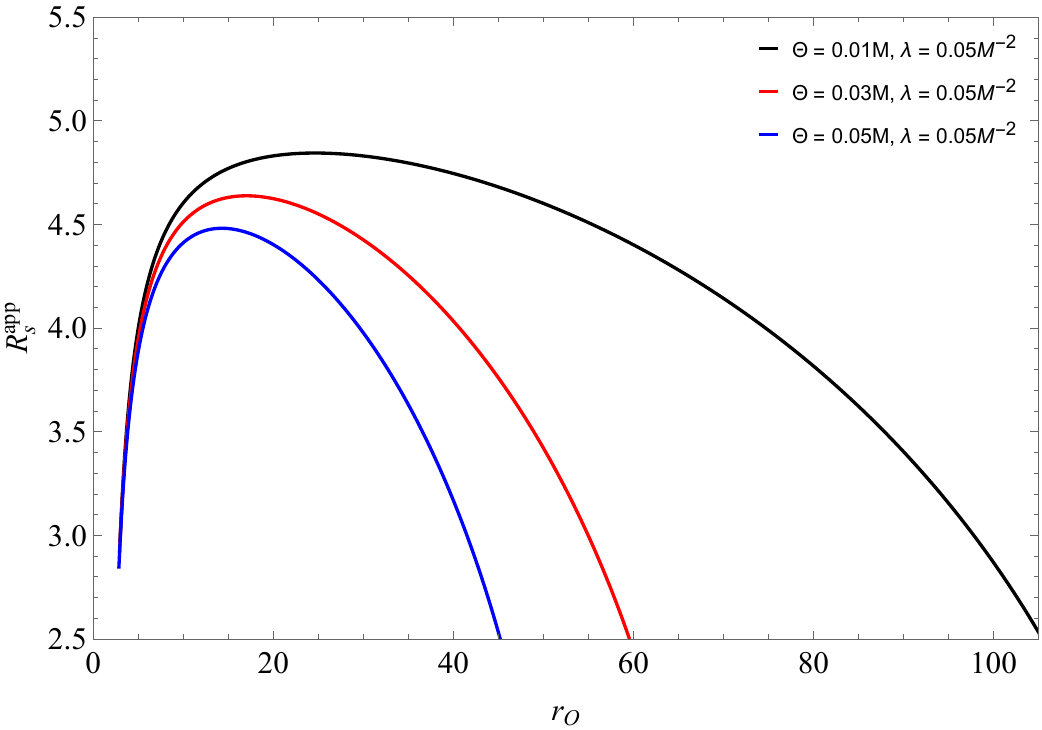}\label{Rslamb005}}
 \quad
 \subfigure[]{\includegraphics[width=.45\textwidth]{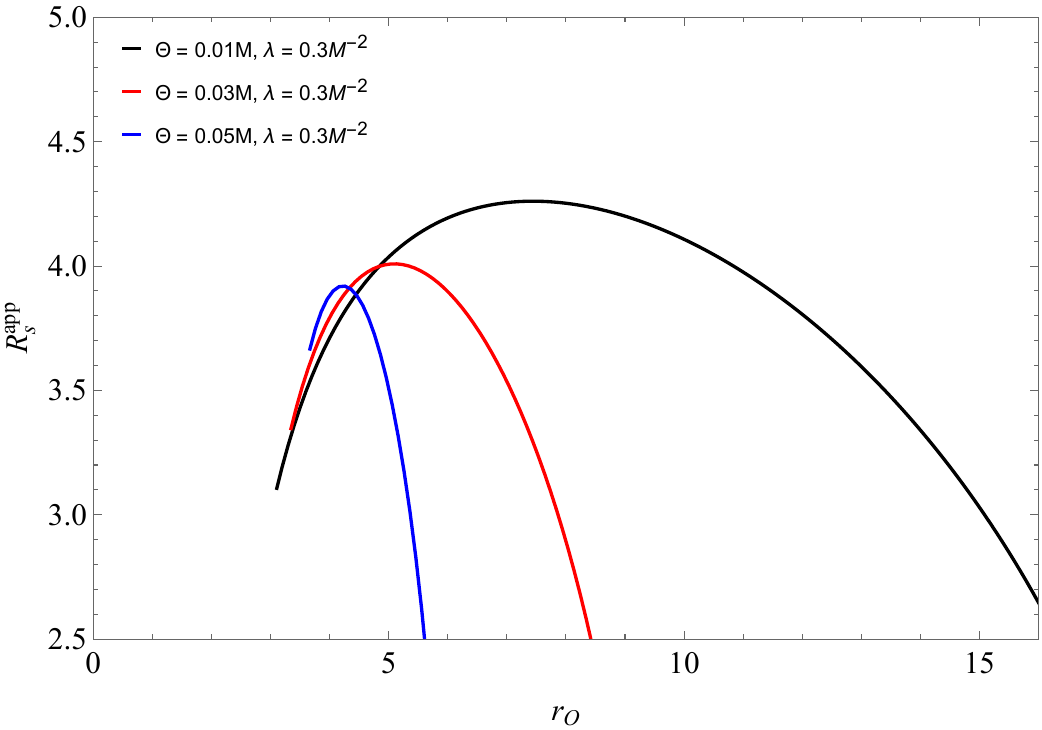}\label{Rslamb012}}
  \caption{\footnotesize{Apparent linear shadow radius $R_{s}^{app}$ as a function of the observer's radial position $r_{O}$, for different values of the noncommutative parameter $\Theta/M=0.01,\ 0.03,\ 0.05$ with (a) $\lambda M^2=0.05$ and (b) $\lambda M^2=0.3$. The curves exhibit a maximum, the magnitude and radial position of which decrease as $\Theta$ and $\lambda$ increase.}}
 \label{plotRapp}
\end{figure}

The shadow of a black hole is related to the absorption of photons near the event horizon. This observable carries direct information about spacetime geometry and serves as one of the probes of strong-field gravity.
To study black hole shadows in de Sitter-like geometries, as opposed to asymptotically flat geometries, such as the Schwarzschild metric, where there is a direct relationship with the critical impact parameter, one must account for a static observer at a finite position, necessitated by the presence of a cosmological horizon. This approach has been explored in various studies in the literature~\cite{Perlick:2018iye, Perlick:2021aok, Roy:2020dyy}. Specifically, we consider an observer fixed at a spatial position $O$ in the equatorial plane ($r_{O}$, $\theta_{O}=\pi/2$, $\phi_{O}$), such that $r_{ph}\leq r_{O}< r_{c}$. The observer must be located outside the photon sphere for the shadow's boundary to be visible. The angular radius $\vartheta$ of the shadow's boundary is given by
\begin{equation}
\tan\vartheta= \lim_{\Delta x\rightarrow 0}\dfrac{\Delta y}{\Delta x}
\end{equation}
where ($x$, $y$) are coordinates oriented along the radial and azimuthal directions in the observer's vicinity. Starting from the metric \eqref{metric1}  and employing equations \eqref{EL} and \eqref{eqEner} to derive $\dot{r}^{2}/\dot{\phi}^{2} = (dr/d\phi)^{2}$ can establish the following relationship
\begin{equation}
\tan\vartheta =r_{O}\sqrt{f(r_{O})}\left(\dfrac{d\phi}{dr}\right)_{r=r_{O}} \Rightarrow \tan^{2}\vartheta = -\dfrac{f(r_{O})L^{2}}{r_{O}^{2}\mathcal{V}(r_{O})}.
\end{equation}
Thus, using elementary trigonometry, we can express the angular radius of the shadow of a spherically symmetric black hole in four dimensions, as seen by a static observer at $O$, as follows:
\begin{equation}
\sin\vartheta =\dfrac{\sqrt{f(r_{O})}}{r_{O}}b_{c}.
\end{equation}
Similarly, the apparent linear shadow radius is given by $R_{s}^{app} = r_{O}\sin\vartheta = \sqrt{f(r_{O})}b_{c}$. In Figure~\ref{plotRapp} we observe the behavior of the apparent linear radius as a function of the observer's radial, position $r_{O}$, for various combinations of the noncommutative parameter $\Theta$ and the cosmological parameter $\lambda$. The apparent linear shadow radius exhibits non-monotonic behavior: it initially increases with the observer's position, reaches a maximum, and subsequently decreases as it approaches the cosmological horizon in each case. Increasing $\Theta$ or $\lambda$ reduces the maximum apparent radius and shifts its location to smaller radial distances. Since $b_{c}$ is independent of the observer's position, the extrema of $R_{s}^{app}$ are determined by the condition $f'(r_{O})=0$, other words, the maximum corresponds to the static equilibrium radius of the spacetime, where the gravitational and cosmological contributions to the radial acceleration balance each other out.

\begin{figure}[htbp]
 \centering
\subfigure[]{\includegraphics[width=.45\textwidth]{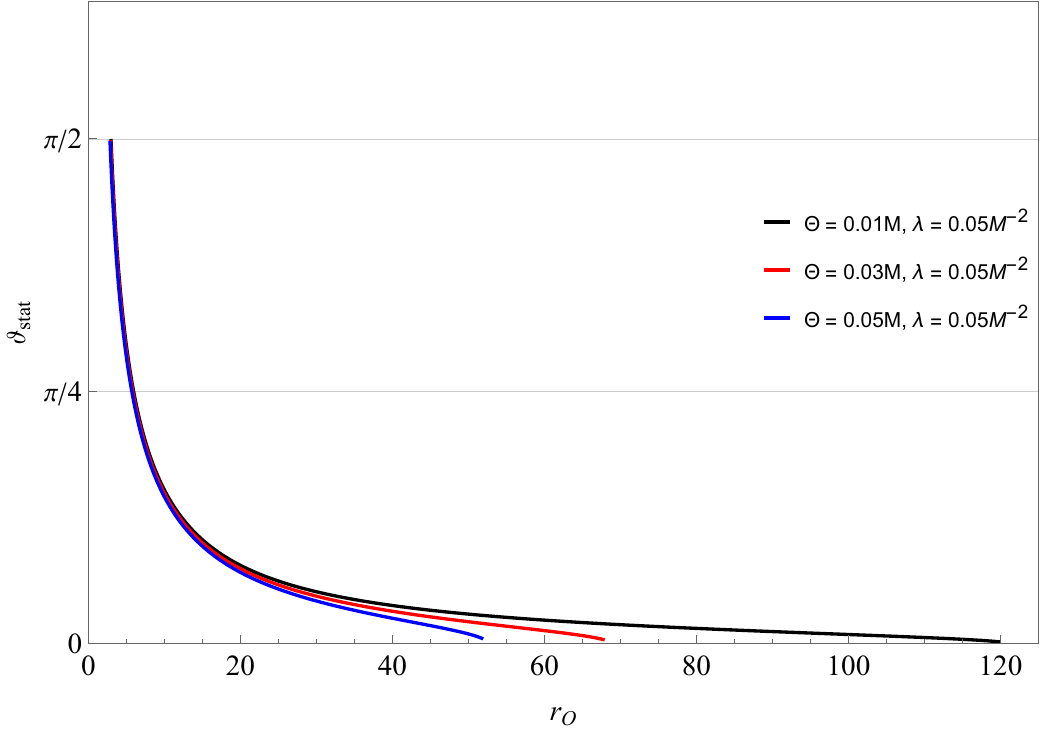}\label{angulolambda005}}
 \quad
 \subfigure[]{\includegraphics[width=.45\textwidth]{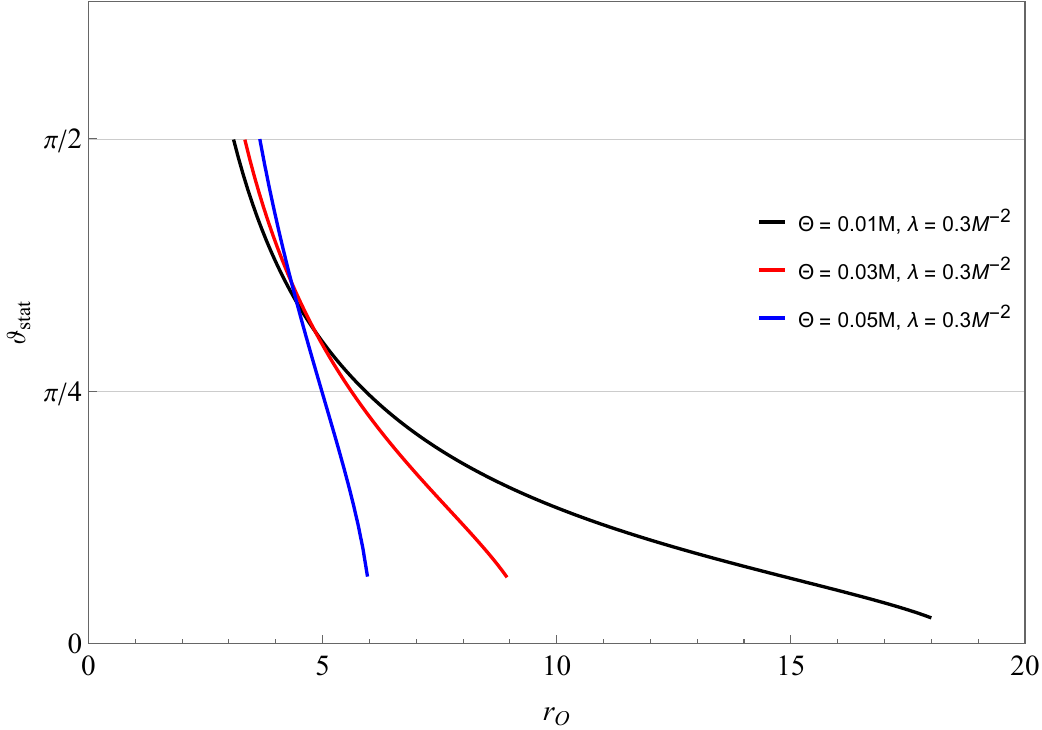}\label{angulolambda012}}
  \caption{\footnotesize{Angular radius of the shadow $\vartheta_{stat}$ as measured by a static observer, shown as a function of the radial position $r_{O}$, for different values of $\Theta/M=0.01,\ 0.03,\ 0.05$, with (a) $\lambda M^2=0.05$ and (b) $\lambda M^2=0.3$. The angular radius decreases as $r_{O}$ increases, approaching zero as the cosmological horizon is reached.}}
 \label{plottheta_stat}
\end{figure}

In Fig.~\ref{plottheta_stat}, we present the angular radius of the shadow for a static observer, given by $\vartheta_{stat} = \arcsin\left(b_{c}\sqrt{f(r_{O})}/r_{O}\right)$, this expression assumes $0 \leq\vartheta_{stat}\leq \pi/2$, which is appropriate for $r_{O}<r_{c}$. The figure shows that the angular radius of the shadow decreases monotonically as $r_{O}$ increases in the region outside the photon sphere. In particular, $\vartheta_{stat}$ approaches zero as the observer nears the cosmological horizon, at smaller radial distances, thereby shrinking the radial domain accessible to static observers.
Although the apparent linear radius may exhibit a maximum, the angular radius measured by a static observer decreases continuously outside the photon sphere, and approaches zero as $r_{O}\rightarrow r_{c}$.

\begin{table}[h!]
	\begin{center}
	\caption{\footnotesize{Radius of the photon sphere $r_{ph}$, radius of the cosmological horizon $r_{c}$, radial position $r_{\max}$ of the maximum radius of the apparent linear shadow, and its corresponding value $R_s^{app(max)}$, for different values of the noncommutative parameter and the cosmological parameter.}} 
	\label{tab3}	
	\begin{tabular}{|c||c||c|c|c|c|c}
	\hline
 $ \lambda M^{2}  $ & $\Theta/M $   &  $r_{max}/M$ &   $R_{s}^{app (max)}/M$ &$    r_{ph}/M     $ &  $    r_{c}/M     $   \\
	\hline
	\multirow{3}{*}{$ 0.05 $}
& 0.01 & 24.6354   & 4.84518 & 2.96988 & 120.963 \\
& 0.03 & 17.0190   & 4.63880 & 2.90444 & 68.8108 \\
& 0.05 & 14.2866   & 4.48215 & 2.83060 & 52.5962\\
	\hline
	\hline
	\multirow{3}{*}{$ 0.30 $}
& 0.01 & 7.44215 & 4.26068 & 3.09699 & 18.7715 \\
& 0.03 & 5.09611 & 4.00880 & 3.33661 & 9.48551 \\
& 0.05 & 4.22548 & 3.92001 & 3.65974 & 6.06186 \\
	\hline
 	\end{tabular}
	\end{center}
\end{table}
For a fixed value of $\lambda$, increasing the noncommutative parameter $\Theta$ reduces both the maximum apparent radius of the shadow and its corresponding radial position. In Table \ref{tab3}, for $\lambda M^2=0.05$, increasing $\Theta/M$ from 0.01 to 0.05 causes the linear radius of the apparent shadow, $R_s^{app(max)}/M$ to decrease from approximately 4.84 to 4.48, while $r_{\max}/M$ decreases from 24.64 to 14.29. Similar behavior is observed for $\lambda M^2=0.3$.
The position of the maximum is determined by the condition $f'(r_{max})=0$, which corresponds to the static equilibrium radius of the spacetime. Furthermore, the results show that increasing either $\Theta$ or $\lambda$ reduces the radius of the cosmological horizon, thereby restricting the radial region accessible to static observers.

Another interesting result is that the radius of the photon sphere exhibits a dependence on $\Theta$ that varies according to the value of $\lambda$. For $\lambda M^2=0.05$, $r_{ph}$ decreases as $\Theta$ increases, whereas the opposite behavior is observed for $\lambda M^2=0.3$. 
These results demonstrate the distinction between the geometric properties of the photon sphere and the apparent size of the shadow as measured by static observers. In particular, although the radius of the photon sphere may increase with $\Theta$, the maximum linear apparent radius of the shadow can still decrease, due to the dependence of $R_s^{app}$ on the metric function evaluated at the observer's position $f(r_{O})$.

\section{CONCLUSIONS}
\label{conc}
In this work, we study the thermodynamics properties, quasinormal modes, and shadow radius for a new effective metric of a noncommutative dS-Schwarzschild black hole by introducing a Lorentzian mass distribution that incorporates noncommutativity effects. The resulting metric function exhibits an effective cosmological constant, a global monopole term, and an effective charge, elements that arise from the noncommutativity parameter $\Theta$ and the coupling constant $\lambda$.
Thermodynamic analysis showed that the noncommutativity parameter significantly modifies the thermal behavior of the black hole. The Hawking temperature deviates from the standard Schwarzschild case, and the black hole heat capacity exhibits a zero point, signaling the existence of a stable remnant with a minimum mass of $M_{min}\approx 8\Theta(1-128\lambda\Theta^{2})$. This remnant formation, within the expansion limits considered in this work, suggests that noncommutative effects may provide a natural mechanism to prevent the complete evaporation of black holes.

To analyze the quasinormal modes of massless scalar perturbations, we use the sixth-order WKB approximation. Increase $\lambda$ generally reduces both the oscillation frequency and the damping rate. The influence of $\Theta$ on the real part of the quasinormal frequencies depends on the value of $\lambda$, exhibiting a reversal in its behavior.
This characteristic also appears in the angular frequency of unstable circular null geodesics. The Lyapunov exponent decreases with both parameters within the investigated range, consistently indicating a reduction in the instability of photon orbits. The correspondence between quasinormal frequencies and the properties of unstable null geodesics was verified in the eikonal limit.

Finally, we analyze the critical impact parameter and the black hole shadow, considering an observer at a finite radial position and accounting for the presence of a cosmological horizon. We find that the critical impact parameter exhibits an inversion in its dependence on $\Theta$ as $\lambda$ increases. Conversely, the maximum apparent linear radius of the shadow decreases as non-commutativity and cosmological coupling increase. This maximum occurs at the static equilibrium radius, where the gravitational and cosmological contributions balance each other. These results show the distinction between the critical impact parameter and the apparent size of the shadow in de Sitter-type spacetimes.

{\acknowledgments We thank CNPq and CAPES for partial financial support. M.A.A, F.A.B and E.P  acknowledges support from CNPq (Grant nos. $301683/2025-5$, $309092/2022-1$ and $304290/2020-3$ ). JAVC thanks the Paraíba State Research Support Foundation (FAPESQ) (Grant No. $22/2025$) for financial support. }

\bibliographystyle{plainurl}

\end{document}